\documentclass[10pt,twocolumn]{article}

\input{glyphtounicode}
\usepackage{cmap}
\usepackage[T1]{fontenc}
\usepackage[utf8]{inputenc}
\usepackage{mathptmx}
\usepackage[scaled=0.90]{helvet}
\usepackage{courier}
\usepackage{microtype}
\usepackage[letterpaper,top=1.02in,bottom=1.02in,left=1.036in,right=1.036in,columnsep=0.22in,includeheadfoot,headheight=13.6pt,headsep=8pt,footskip=15pt]{geometry}

\usepackage{amsmath,amssymb}
\usepackage{graphicx}
\usepackage{booktabs}
\usepackage{tabularx}
\usepackage{array}
\usepackage{xcolor}
\usepackage[font=footnotesize,labelfont=bf,skip=3.2pt]{caption}
\usepackage{fancyhdr}
\usepackage{cite}
\usepackage{url}
\usepackage{hyperref}

\newcommand{\mTotalCampaigns}{51}
\newcommand{\mLlmRfourCount}{81}
\newcommand{\mDitRfourCount}{9}

\newcommand{\mQtsHtwentyBase}{1{,}514.4}
\newcommand{\mQtsHtwentyRsinfer}{1{,}483.1}
\newcommand{\mQtsHtwentyNoSimB}{2{,}743.8}
\newcommand{\mQtsHtwentyRfour}{4{,}577.8}
\newcommand{\mQtsHtwentySpd}{3.02\ensuremath{\times}}
\newcommand{\mQtsHtwentyVsRsinfer}{3.09\ensuremath{\times}}
\newcommand{\mQtsHtwentyB}{3{,}602.4}
\newcommand{\mQtsHtwentyBSpd}{2.76\ensuremath{\times}}
\newcommand{\mQtsHtwentyBGain}{+31.3\%}
\newcommand{\mQtsHtwentyTpot}{2.40}

\newcommand{\mQtsProBase}{644.3}
\newcommand{\mQtsProRfour}{2{,}502.7}
\newcommand{\mQtsProSpd}{3.88\ensuremath{\times}}
\newcommand{\mQtsProVsCold}{+11.7\%}
\newcommand{\mQtsProB}{2{,}107.9}
\newcommand{\mQtsProBSpd}{3.39\ensuremath{\times}}
\newcommand{\mQtsProDuty}{56.9\%}

\newcommand{\mQteProBase}{809.8}
\newcommand{\mQteProSixhCold}{2{,}677.3}
\newcommand{\mQteProThirtymRfour}{2{,}681.7}
\newcommand{\mQteProSixhRfour}{3{,}146.3}
\newcommand{\mQteProSixhSpd}{3.89\ensuremath{\times}}
\newcommand{\mQteProSixhB}{4{,}281.4}
\newcommand{\mQteProSixhBSpd}{5.30\ensuremath{\times}}
\newcommand{\mQteProPatchNoDiff}{2{,}872.7}
\newcommand{\mQteProPatchGain}{+9.52\%}

\newcommand{\mQteHtwentyBase}{1{,}052.0}
\newcommand{\mQteHtwentyRed}{2{,}625.3}
\newcommand{\mQteHtwentyRfour}{2{,}643.9}
\newcommand{\mQteHtwentySpd}{2.51\ensuremath{\times}}
\newcommand{\mQteHtwentyB}{3{,}381.5}
\newcommand{\mQteHtwentyBSpd}{3.21\ensuremath{\times}}
\newcommand{\mQteHtwentyHeight}{814.5}
\newcommand{\mQteHtwentyTpot}{4.55}

\newcommand{\mGlmProBase}{615.5}
\newcommand{\mGlmProRfour}{1{,}314.4}
\newcommand{\mGlmProSpd}{2.14\ensuremath{\times}}
\newcommand{\mGlmProVsCold}{+42.9\%}
\newcommand{\mGlmProB}{1{,}520.8}
\newcommand{\mGlmProBSpd}{2.55\ensuremath{\times}}
\newcommand{\mGlmHtwentyBase}{855.9}
\newcommand{\mGlmHtwentySixhRfour}{1{,}427.8}
\newcommand{\mGlmHtwentySixhSpd}{1.67\ensuremath{\times}}
\newcommand{\mGlmHtwentySixhVsCold}{+23.1\%}
\newcommand{\mGlmHtwentySixhB}{1{,}485.3}

\newcommand{\mDsBase}{693.3}
\newcommand{\mDsRtwoBest}{1{,}101.6}
\newcommand{\mDsRtwoSpd}{1.59\ensuremath{\times}}
\newcommand{\mDsRtwoB}{1{,}378.3}
\newcommand{\mDsRtwoBSpd}{1.81\ensuremath{\times}}
\newcommand{\mDsColdRfour}{1{,}033.7}
\newcommand{\mDsColdB}{1{,}270.3}
\newcommand{\mDsRtwoTpot}{7.85}
\newcommand{\mDsObsGain}{+47.7\%}
\newcommand{\mDsRtwoMaxSpd}{23.3\ensuremath{\times}}
\newcommand{\mWanBase}{10.75}
\newcommand{\mWanRfour}{7.36}
\newcommand{\mWanSpd}{1.46\ensuremath{\times}}
\newcommand{\mQtsHeighthundredBase}{1{,}134.9}
\newcommand{\mQtsHeighthundredRfour}{3{,}737.3}
\newcommand{\mEtwoeSpdRange}{1.59--3.89\ensuremath{\times}}

\newcommand{\mRevaTrials}{282}
\newcommand{\mRevaValidParents}{250}
\newcommand{\mRevaEligible}{164}
\newcommand{\mRevaCorrect}{120}
\newcommand{\mRevaPooledAcc}{73.2\%}
\newcommand{\mRevaOom}{91/91}
\newcommand{\mRevaVetoPrune}{23.4\%}
\newcommand{\mOverlapSpd}{2.26\ensuremath{\times}}
\newcommand{\mAsyncSpd}{1.29\ensuremath{\times}}
\newcommand{\mOverlapPfivezero}{48.1\%}
\newcommand{\mSglangRcRtwo}{5.87}
\newcommand{\mVllmRcRtwo}{33.78}
\newcommand{\mAlignedGainMin}{11.7\%}
\newcommand{\mAlignedGainMax}{42.9\%}

\definecolor{navy}{HTML}{1B365D}
\definecolor{teal}{HTML}{0F766E}
\definecolor{amber}{HTML}{B45309}
\definecolor{crimson}{HTML}{991B1B}
\definecolor{slate}{HTML}{334155}
\definecolor{muted}{HTML}{64748B}
\definecolor{softbg}{HTML}{F8FAFC}
\definecolor{softnavy}{HTML}{EFF6FF}
\definecolor{linegray}{HTML}{CBD5E1}
\definecolor{ink}{HTML}{0F172A}

\hypersetup{
  colorlinks=true,
  linkcolor=navy,
  citecolor=navy,
  urlcolor=navy,
  pdftitle={FastRSI Technical Report: Fast, Non-Intrusive Recursive Self-Improvement on Production Inference Engines},
  pdfauthor={Yifei Wu, Luping Wang, Jiyu Luo, Weigao Chen, Haoran Geng, Wenchao Wu, Rui Zhang, Yonghe Zhang}
}

\begin{document}

\twocolumn[{%
\begin{@twocolumnfalse}
\begin{center}
  {\LARGE\bfseries FastRSI Technical Report\par}
  \vspace{2.0mm}
  {\large Fast, Non-Intrusive Recursive Self-Improvement\\on Production Inference Engines\par}
  \vspace{2.8mm}
  {\normalsize\bfseries Yifei Wu, Luping Wang, Jiyu Luo, Weigao Chen, Haoran Geng, Wenchao Wu, Rui Zhang, Yonghe Zhang\par}
  \vspace{1.1mm}
  {\small Alibaba Group \quad$\cdot$\quad December 2026\par}
\end{center}
\vspace{2.0mm}
\noindent\rule{\textwidth}{0.6pt}
\vspace{1.1mm}

\begin{abstract}
\noindent
Testing a local edit to a scheduler, memory pool, or GPU kernel on a serving engine costs minutes of cold restarts as workers reload unchanged weights and recapture CUDA graphs. Without a queueing model, coding agents waste GPU trials, while serial host work leaves GPUs underutilized; live patching risks stale graph replay, and replacing the engine breaks upstream compatibility.

We present \textbf{FastRSI}, a removable closed-loop optimization system for unmodified production inference engines behind a five-method adapter without forks. First, its runtime replaces an \emph{engine generation} (scheduler, memory pools, and captured graphs) rather than the worker process: native constructors over resident workers, communicators, and weights (\texttt{R2}) rebuild generations in 4.4--8.8~s on SGLang stress suites and 13.6--30.2~s on a 511~GB MoE, while incompatible edits use worker-group replacement (\texttt{R3}) with pre-CUDA staging and weight-vault reuse. Second, \textbf{RevaFX}, FastRSI's internal performance model, replays the engine's unmodified Python scheduler on a virtual clock, pairing FX capacity checks with candidate ranking without throughput vetoes. Third, fresh upstream processes certify promoted artifacts with zero FastRSI dependencies (\texttt{R4}).

Evaluated with \texttt{DeepSeek-\allowbreak V4.1-\allowbreak Flash} on SGLang and SGLang-Diffusion across RTX PRO~5000, H20, and H800 clusters (plus SGLang/vLLM \texttt{R2}/\texttt{R3} suites), FastRSI reaches \mOverlapSpd\ the trial rate of serial cold restarts in an 8-candidate replay and lifts certified online throughput by \mAlignedGainMin--\mAlignedGainMax\ over cold-restart search across five standard-checkpoint ablations (+6.6\% online and \mDsObsGain\ obs/h on a 4~h, 511~GB MoE run). Promoted artifacts deliver \mEtwoeSpdRange\ online LLM speedups (up to \mQteProSixhBSpd\ Batch-128) and \mWanSpd\ faster Wan2.2 generation with exact RGB frames, beating external baselines by +20.8\%--119.4\% online in three matched groups and matching within +0.7\% ($-$37.2\% TPOT) in the fourth.
\end{abstract}
\vspace{1.2mm}
\noindent\rule{\textwidth}{0.6pt}
\vspace{1.4mm}
\end{@twocolumnfalse}
}]

\section{Introduction}
\label{sec:intro}

Modern inference clusters serve dense transformers, sparse Mixture-of-Experts (MoE) models with hybrid linear attention~\cite{gateddeltanet}, low-precision quantized checkpoints~\cite{nvfp4}, and multi-step video diffusion transformers (DiTs)~\cite{wan} on rapidly evolving engines such as vLLM~\cite{vllm}, SGLang~\cite{sglang}, and SGLang-Diffusion. Goodput depends on coordinated choices across distributed parallelism, continuous-batching schedulers, paged memory pools, and GPU kernels, where changing one layer shifts constraints in the others: repartitioning tensor, data, or expert parallelism ($\mathrm{TP}/\mathrm{DP}/\mathrm{EP}$) simultaneously alters collective payload sizes, per-GPU KV headroom, and GEMM batch dimensions. Because offline kernel synthesizers tune isolated operators on fixed shapes~\cite{kernelbench,aicudaengineer,alphaevolve} and miss queueing or memory-pool coupling, adapting a reserved deployment requires closed-loop Recursive Self-Improvement (RSI)~\cite{infrarsi,seis}, in which an external coding agent iteratively refines the stack from live execution feedback.

On production stacks, closed-loop RSI is bottlenecked by verification latency, observability, and attribution rather than code generation (\S\ref{sec:motivation})~\cite{fleetrsi}. Stock workers follow a boot-once process model that binds mutable Python and C++ code to sharded weights, memory pools, NCCL communicators, and captured CUDA graphs, forcing multi-minute restarts even on local edits. Agents reading static source files also lack a model of continuous-batching queues, collective overlap, and device-memory limits; in our profiled unscreened MoE campaign, 95 of 99 GPU-executed proposals (96.0\%) faulted or yielded no throughput gain (\S\ref{sec:bottlenecks}). Worse, serializing host deliberation, compilation, and restarts with GPU benchmarks leaves 8-GPU servers below 20\% compute utilization for roughly nine-tenths of wall-clock time.

Prior serving RSI systems trade upstream compatibility against reload latency (\S\ref{sec:design_goals}). Modular runtimes such as RSInfer~\cite{rsinfer} organize execution around explicit unit manifests and model-specific packages for rapid live updates, requiring dedicated unit integration when starting from an upstream SGLang or vLLM deployment. Conversely, fork-based systems such as RedRSI-Serve~\cite{redrsi} embed hot-swap hooks inside adapted engine repositories, coupling live mutations and exported patches to fork-maintained state and risking warm-measurement drift unless promoted artifacts are re-verified in clean stock processes.

Our key observation is that rapid experimentation does not require mutating live execution state: a production engine only needs to expose a \emph{quiesced generation-reconstruction boundary}. Because concurrent serving benchmarks already run for 35--45~s in our profiled workloads, rebuilding an engine generation in 4.4--8.8~s via native constructors captures most of the available trial-rate gain without patching active CUDA-graph pointers or chasing upstream internal attributes. We apply the same reuse principle to performance prediction: standalone discrete-event simulators drift from upstream scheduling policies, whereas hard admission gates discard valid patches that exploit unmodeled speculation or custom kernels. FastRSI therefore reuses each engine's native constructors for generation rebuilds and its unmodified Python scheduler for virtual-clock prediction.

We present \textbf{FastRSI}, a removable closed-loop optimization system for unmodified production inference engines. Without maintaining a persistent fork, FastRSI integrates a generation-based runtime, an internal performance model (\textbf{RevaFX}), and fresh-process certification behind one versioned adapter, exporting a standalone launch configuration and candidate patch with zero runtime dependency upon handback. We make four contributions:
\begin{itemize}\setlength{\itemsep}{0.9pt}\setlength{\parskip}{0.15pt}
  \item \textbf{Coordinated Handover and Resource Ownership (\S\ref{sec:attach_ownership}):} FastRSI acquires exclusive device ownership through \texttt{HostHandover} behind a five-operation \texttt{EngineAdapter}, nesting three managed lifetimes inside that host reservation (a \emph{Session Vault} $\mathcal{L}_{\mathrm{sess}}$ of CUDA Driver VMM allocations and page-locked \texttt{memfd} host segments, a \emph{Worker Group} $\mathcal{L}_{\mathrm{proc}}$, and an \emph{Engine Generation} $\mathcal{L}_{\mathrm{gen}}$) and restoring stock serving via journaled handback.
  \item \textbf{Generation-Based Reconstruction (\S\ref{sec:hier_fv}--\S\ref{sec:r2_hazards}):} FastRSI relies on quiesced \texttt{R2} ($\mathcal{L}_{\mathrm{gen}}$ rebuilds over resident workers) and \texttt{R3} (worker-group replacement with vault reuse) as its common transition backbone, keeping \texttt{R0}/\texttt{R1} as optional policy plugins. Separating vault content, resident asset epochs, and installed code snapshots enables provenance-routed \texttt{R2} checks, quantized-attribute restoration, and coordinated IPC graph retirement across SGLang and vLLM.
  \item \textbf{Integrated RevaFX Performance Model (\S\ref{sec:revafx}):} Operating as FastRSI's internal modeling and attribution subsystem without throughput-regression vetoes, \emph{RevaFX} pairs FX capacity checks, 12-family operator pricing, and CPU virtual-clock replay of the unmodified SGLang scheduler (\mRevaPooledAcc\ chronological directional agreement on \mRevaCorrect/\mRevaEligible\ eligible comparisons) with \texttt{Worker.\allowbreak profile()} tracing, dual-space candidate lineage, and graph replay tracking.
  \item \textbf{Pre-CUDA Staging and Fresh-Process Certification (\S\ref{sec:exec_overlap}):} Queue-owned leases overlap simulation, JIT compilation, and pre-\texttt{cuda\allowbreak SetDevice} module imports behind active GPU trials, achieving \mOverlapSpd\ the trial rate of serial cold restarts while isolating deployment certification inside fresh upstream processes (\texttt{R4}).
\end{itemize}

We evaluate FastRSI end to end across \mTotalCampaigns\ campaigns driven by \texttt{DeepSeek-\allowbreak V4.1-\allowbreak Flash} on SGLang and SGLang-Diffusion, alongside dual-engine SGLang and vLLM lifecycle suites on NVIDIA RTX PRO~5000, H20, and H800 clusters (\S\ref{sec:eval}). Holding the agent backbone and verification harness fixed, FastRSI improves certified online throughput by \mAlignedGainMin--\mAlignedGainMax\ over serial cold-restart search across five standard-checkpoint ablations (+6.6\% online and \mDsObsGain\ higher observation rate in a 4~h, 511~GB MoE run). Across eight LLM deployments and Wan2.2 video diffusion, promoted artifacts reach \mEtwoeSpdRange\ online LLM speedups over paired stock baselines (up to \mQteProSixhBSpd\ at Batch-128) and \mWanSpd\ Wan2.2 acceleration with identical evaluated RGB frames, while matching or exceeding fresh-process online throughput across all four external comparison groups.

\section{Background and Motivation}
\label{sec:motivation}

\begin{table*}[!t]
\centering
\caption{Representative modification categories in generative serving RSI across LLMs and video diffusion, contrasting invalidated runtime scope and FastRSI's typical transition tiers against stock cold restarts (actual routing follows Eq.~\ref{eq:planner}; \texttt{R4} is independent fresh-process certification).}
\label{tab:mutation_spectrum}
\scriptsize
\setlength{\tabcolsep}{2.8pt}
\begin{tabularx}{\textwidth}{@{}>{\raggedright\arraybackslash}p{2.78cm} >{\raggedright\arraybackslash}X l l l l@{}}
\toprule
\textbf{Modification Category} & \textbf{Representative Edits \& Coupled State} & \textbf{Invalidated Scope} & \textbf{Weights / Comms} & \textbf{Stock Engine} & \textbf{Typical Tier} \\
\midrule
1. Scheduling \& Admission & Request ordering, batch caps, chunked-prefill budgets & Policy / $\mathcal{L}_{\mathrm{gen}}$ & Both intact & Cold restart (85--318~s) & \texttt{R0/R1} (opt.) or \texttt{R2} \\
2. Kernels \& Model Wiring & Custom Triton/conv caches, attention backends, DiT KV & Generation ($\mathcal{L}_{\mathrm{gen}}$) & Both intact & Restart + JIT (85--318+~s) & \texttt{R2} (\texttt{R3} if init/ABI) \\
3. Memory Pools \& Speculation & KV/state pool ratios, radix cache, NEXTN/EAGLE draft & Generation ($\mathcal{L}_{\mathrm{gen}}$) & Main weights intact & Cold restart (85--318~s) & \texttt{R2} (in-process $\mathcal{L}_{\mathrm{gen}}$) \\
4. Parallelism \& Placement & $\mathrm{TP}{=}8 \to \mathrm{DP}{=}2,\mathrm{TP}{=}4,\mathrm{EP}{=}4$, NCCL, DiT pinning & Worker Group ($\mathcal{L}_{\mathrm{proc}}$) & Remap / reshard & Cold restart (85--318~s) & \texttt{R3} (vault reuse) \\
5. Checkpoint \& Quant Loader & Deserialization paths, NVFP4/MXFP4 packing routines & Session Vault ($\mathcal{L}_{\mathrm{sess}}$) & Re-materialize & Cold restart (85--318~s) & \texttt{R3} (process + reload) \\
\bottomrule
\end{tabularx}
\vspace{-4pt}
\end{table*}

\subsection{Cross-Layer Coupling and State Invalidation}
\label{sec:bg_workflow}

Serving engines couple five subsystems under tight device-memory budgets: distributed worker groups hold sharded weights alongside paged KV and recurrent-state pools~\cite{vllm,gateddeltanet} (occupying 77\%--94\% of device memory in our deployments), while captured CUDA graphs fix workspace addresses~\cite{flashinfer} around quantized or custom Triton kernels~\cite{triton} driven by a CPU continuous-batching scheduler~\cite{orca,sarathi}. Repartitioning $\mathrm{TP}/\mathrm{DP}/\mathrm{EP}$ reshapes collective payload sizes, per-GPU KV headroom, and expert GEMM batch dimensions simultaneously, because expert-parallel groups overlap the $\mathrm{DP}\times\mathrm{TP}$ world group on 8-GPU nodes (e.g., $\mathrm{DP}{=}2,\mathrm{TP}{=}4,\mathrm{EP}{=}4$). Enabling speculative draft runners or pinning diffusion text encoders in HBM likewise alters the headroom left for CUDA-graph buckets and cross-step feature caches.

Most optimization edits invalidate far less runtime state than stock engines destroy. In closed-loop serving RSI~\cite{infrarsi,seis,fleetrsi}, agents inspect runtime telemetry, propose edits across the five categories in Table~\ref{tab:mutation_spectrum}, and verify fidelity and throughput. Categories~1--3 invalidate only ephemeral generation state ($\mathcal{L}_{\mathrm{gen}}$: schedulers, KV pools, and captured graphs); mutating Python methods in place risks replaying stale graphs over old tensor pointers~\cite{rsinfer}, yet worker processes, NCCL communicators, and mapped weights ($\mathcal{L}_{\mathrm{proc}}$) remain intact. Category~4 regroups worker processes while reusing compatible serialized checkpoint slabs ($\mathcal{L}_{\mathrm{sess}}$), leaving only Category~5 to modify weight materialization or packing routines.

\begin{figure}[!t]
  \centering
  \includegraphics[width=0.98\columnwidth]{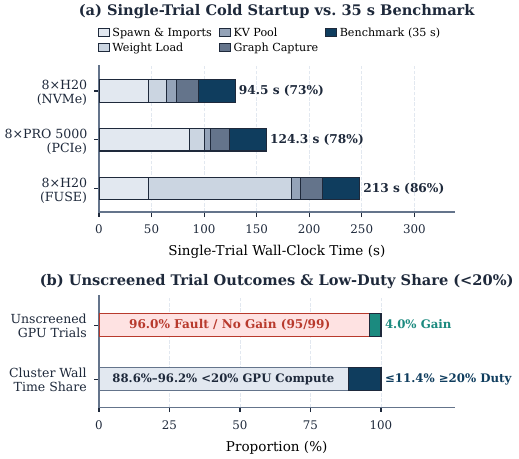}
  \caption{Execution bottlenecks on stock 8-GPU serving stacks. (a)~Across three profiled GLM-5.3-Flash startup setups, cold-boot stages consume 73\%--86\% of single-trial time relative to a 35~s benchmark. (b)~In unscreened closed-loop runs, 96.0\% of executed GPU trials fault or yield no gain, while serial host preparation and restarts leave 8-GPU nodes below our $\ge 20\%$ active-compute threshold for 88.6\%--96.2\% of wall-clock time.}
  \label{fig:motivation}
\end{figure}

\subsection{Bottlenecks on Monolithic Production Stacks}
\label{sec:bottlenecks}

Profiling SGLang, vLLM, and SGLang-Diffusion on 8-GPU NVIDIA H20 NVSwitch (141~GB HBM3e) and RTX PRO~5000 PCIe (72~GB GDDR7) nodes isolates three bottlenecks that dominate closed-loop optimization on unmodified serving stacks (Figure~\ref{fig:motivation}).

\textbf{Boot-once restarts dominate trial latency.} Because stock workers bind mutable code and GPU assets inside a single process, testing a local edit tears down the entire worker group. Across our 8-GPU workloads, inclusive stage timings partially overlap across ranks, spanning worker spawning and importing 5,168 Python/C++ modules with CUDA/NCCL setup (14.4--86.3~s), weight loading (14.0--136.0~s), pool allocation (6.0--9.0~s), and CUDA-graph capture (18.0--188.2~s). On 8-GPU GLM-5.3-Flash (213.8~GB), cold boot takes 94.5~s from local NVMe (73\% of trial time against a 35~s benchmark), 124.3~s (78\%) on RTX PRO~5000 PCIe, and 213~s (86\%) over FUSE. On 511~GB DeepSeek-V4.1-Flash, launch-to-readiness cold boot reaches 317.57~s (rounded stage means: 14.4~s host setup, 115.0~s weight loading, and 188.2~s cold JIT compilation and full-bucket graph capture).

\textbf{Unguided search wastes GPU trials, while static vetoes discard winners.} Reading static source code or counting isolated FLOPs misses continuous-batching queues, prefix eviction, graph padding, and compute--NCCL overlap. In an unscreened MoE campaign (182 proposals, with 83 filtered by syntax or static preflight), 95 of 99 GPU-executed proposals (96.0\%) faulted or yielded no gain, burning 107.1 active 8-GPU node-minutes for 4 valid speedups (Figure~\ref{fig:motivation}b). Converting approximate simulator scores into hard admission vetoes fails in the opposite direction by discarding real breakthroughs from unmodeled speculation or custom fused kernels (\S\ref{sec:eval_ablations}). Unconstrained scoring invites measurement traps as well: lossy dynamic FP8 on Wan2.2 cut latency to 5.25~s while dropping PSNR to 23.3~dB, and scoring sequential trials against a shifting warm worker conflates patch merit with baseline drift.

\textbf{Host--GPU serialization leaves accelerators underutilized.} Running agent reasoning (20--90~s), compilation, and module imports (43--86~s) serially with 25--45~s GPU benchmarks stalls the cluster: all 8 GPUs sit at 0.0\% median utilization during host phases, capping active GPU duty ($\ge 20\%$ \texttt{nvidia-smi} compute) at 3.8\%--11.4\% on serial cold-restart loops (Figure~\ref{fig:motivation}b).

\subsection{The Serving RSI Design Space}
\label{sec:design_goals}

\begin{table}[!t]
\centering
\caption{Design-space comparison across serving RSI systems ($\bullet$ native support, $\circ$ partial / fork- or runtime-coupled, $\times$ not provided; \emph{Upstream}: direct attachment to unmodified upstream SGLang/vLLM; \emph{Perf.\ Model}: in-loop performance model / scheduler replay; \emph{Stock \texttt{R4}}: zero-dependency upstream certification. FastRSI is evaluated end-to-end on SGLang/SGLang-Diffusion and on \texttt{R2/R3} lifecycle suites for vLLM).}
\label{tab:design_space}
\scriptsize
\setlength{\tabcolsep}{1.9pt}
\begin{tabularx}{\columnwidth}{@{}l c >{\raggedright\arraybackslash}X c c c@{}}
\toprule
\textbf{System} & \textbf{Upstream} & \textbf{Primary Reload Path} & \textbf{Perf.\ Model} & \textbf{DAG} & \textbf{Stock \texttt{R4}} \\
\midrule
Ad-hoc Cold Loop & $\bullet$ & Full restart (85--318~s) & $\times$ & $\times$ & $\bullet$ \\
RSInfer~\cite{rsinfer} & $\times$ & Transactional unit hot-reload & $\times$ & $\bullet$ & $\times$ \\
RedRSI-Serve~\cite{redrsi} & $\times$ & Fork multi-tier hot-swap & $\times$ & $\circ$ & $\circ$ \\
FleetRSI~\cite{fleetrsi} & $\circ$ & Disaggregated worker pool & $\circ$ & $\circ$ & $\circ$ \\
Assay~\cite{assay} & $\bullet$ & Gate-guarded restart loop & $\times$ & $\circ$ & $\bullet$ \\
\textbf{FastRSI} & $\bullet$ & \textbf{Removable \texttt{R2/R3} + Vault} & $\bullet$ & $\bullet$ & $\bullet$ \\
\bottomrule
\end{tabularx}
\end{table}

Existing serving RSI systems force an unnecessary trade-off between upstream compatibility and fast iteration (Table~\ref{tab:design_space}). Modular runtimes such as RSInfer~\cite{rsinfer} and engine generators such as $\mu$Smith~\cite{musmith} achieve fast unit updates or custom kernels on their own engines, but adopting them on an upstream SGLang or vLLM stack requires model- and hardware-specific package integration (\S\ref{sec:eval_community}). Fork-based systems such as RedRSI-Serve~\cite{redrsi} maintain RSI-adapted engine branches for multi-tier hot-swapping and cached topology reboots, tying exported patches to fork-specific hooks (\S\ref{sec:eval_ablations}). None of these systems embeds a virtual-clock scheduler model inside the proposal loop, while cluster-level disaggregation (FleetRSI~\cite{fleetrsi}) and gate-guarded restart harnesses (Assay~\cite{assay}) operate at orthogonal layers that complement FastRSI's generation reconstruction and integrated RevaFX replay.

\section{System Overview and Candidate Walkthrough}
\label{sec:arch}

\begin{figure*}[!t]
  \centering
  \includegraphics[width=\textwidth]{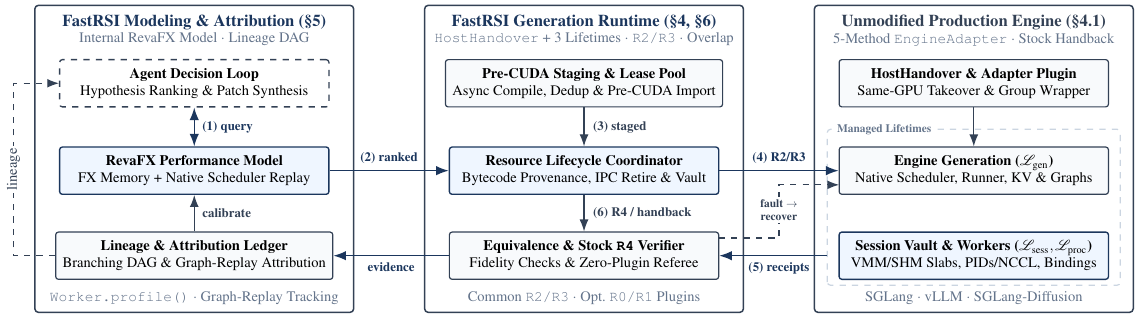}
  \caption{FastRSI architecture and six-step workflow. Within one removable plugin, FastRSI's runtime reuses native engine constructors while its internal RevaFX subsystem replays the engine's unmodified Python scheduler; every warm win must pass fresh stock-process (\texttt{R4}) certification before promotion.}
  \label{fig:arch}
\end{figure*}

FastRSI ships as a single installable, removable Python wheel. Given a standard serving launch command (such as \texttt{sglang.\allowbreak launch\_\allowbreak server} or \texttt{vllm serve}) over an upstream repository $T_0$, a multi-regime traffic suite, and an equivalence contract, FastRSI attaches to the target GPUs and drives closed-loop optimization across its runtime, internal RevaFX performance model, and certification planes. Before uninstalling, it certifies promoted winners in a hook-free stock subprocess (\texttt{R4}), leaving behind a standalone launch configuration and minimal \texttt{git diff}.

We trace one promoted candidate from our 8$\times$RTX PRO~5000 Qwen3.8-Flash campaign through Figure~\ref{fig:arch}, where the synthesized patch caches dtype-cast weights inside SGLang's hybrid short-convolution layer alongside chunked-prefill tuning:
\begin{enumerate}\setlength{\itemsep}{0.9pt}\setlength{\parskip}{0.15pt}
  \item \textbf{In-loop bottleneck diagnosis (Step~1):} The agent queries RevaFX on CPU to screen $\mathrm{DP}{=}2$, $\mathrm{TP}{=}4$, $\mathrm{EP}{=}4$ layouts and KV headroom without touching GPUs, then triggers on-demand \texttt{Worker.\allowbreak profile()} tracing to flag repeated \texttt{aten::to/\allowbreak \_to\_copy} casts inside hybrid short convolutions.
  \item \textbf{Lineage-anchored submission (Step~2):} The agent commits an immutable snapshot anchored to its logical parent (\texttt{authored\_\allowbreak from}) in FastRSI's candidate DAG. Because zero-weight replay skips custom dtype-cache kernels, RevaFX reports its operator coverage and forwards the patch without a static throughput veto.
  \item \textbf{Pre-CUDA staging (Step~3):} While GPUs run the active trial, FastRSI's staging lane deduplicates content hashes and warms JIT caches in $\mathcal{L}_{\mathrm{sess}}$. When a queued trial changes topology, standby workers preload our profiled SGLang stack's 5,168 Python/C++ modules and park before \texttt{cuda\allowbreak SetDevice}, deferring CUDA primary-context initialization with zero rank GPU memory allocated.
  \item \textbf{Provenance-routed \texttt{R2} rebuild (Step~4):} Once the active trial drains, the coordinator checks the full executable diff against the active resident asset epoch $\mathcal{A}_w(a)$ and adapter rebinding contract, running a quiesced \texttt{R2} transition that retires IPC handles, CUDA graphs, and KV pools, rebinds \texttt{CodeType} objects without re-running module initializers, and calls SGLang's native constructors over resident weights.
  \item \textbf{Fidelity screening and graph tracking (Step~5):} Concurrent benchmarks execute under target-token shift screening ($\Delta p_{\mathrm{cal}} \le 0.060$); the trial receipt links capture-time Python call sites to replayed \texttt{CUDA\allowbreak Graph} instances across ranks, logs multi-anchor deltas, and updates RevaFX's calibration anchors.
  \item \textbf{Fresh-process \texttt{R4} certification and handback (Step~6):} Warm \texttt{R0}--\texttt{R3} scores never directly update the certified incumbent; advancing the warm frontier triggers multi-regime evaluation in a fresh upstream process (\texttt{R4}), confirming an incremental \mQteProPatchGain\ online gain at the tuned configuration before FastRSI restores stock serving.
\end{enumerate}

\section{Runtime Lifetimes and Generation Reconstruction}
\label{sec:managed_exec}

\begin{figure*}[!t]
  \centering
  \includegraphics[width=\textwidth]{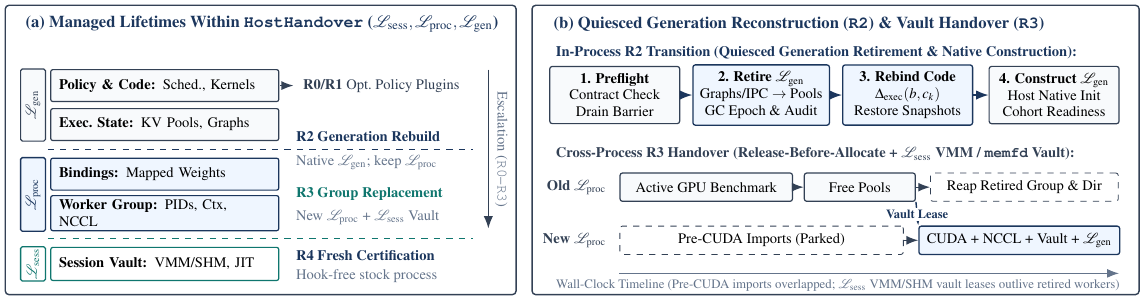}
  \caption{Coarse-grained resource ownership and whole-generation transition protocols. (a)~FastRSI separates session-vault assets ($\mathcal{L}_{\mathrm{sess}}$, including out-of-process VMM and pinned-SHM weight slabs), worker-group state ($\mathcal{L}_{\mathrm{proc}}$, workers, NCCL, and mapped bindings), and generation state ($\mathcal{L}_{\mathrm{gen}}$), using native \texttt{R2/R3} reconstruction as its common transition mechanism and \texttt{R0/R1} as optional fast plugins prior to stock certification (\texttt{R4}). (b)~Four-phase SGLang \texttt{R2} transaction and overlapped \texttt{R3} handover.}
  \label{fig:lifetimes}
\end{figure*}

\subsection{Live Attach and Four-Level Resource Ownership}
\label{sec:attach_ownership}

Production clusters launch standard engine entrypoints under external orchestrators. Rather than maintaining an engine fork or injecting implicit startup hooks such as \texttt{sitecustomize}, FastRSI unifies direct launches and same-GPU takeovers through an explicit \textbf{HostHandover} contract, separating server launch from device ownership via four callbacks: GPU UUID inventory (\texttt{devices}), host quiescence (\texttt{release}), stock relaunch (\texttt{launch}), and endpoint identity readback (\texttt{deployed}). At a round boundary, FastRSI journals the baseline recipe and GPU UUIDs, invokes \texttt{release()} to wait for host exit, strips ambient policy variables, and launches a version-pinned wrapper (\texttt{ManagedServer}) on the released GPUs. Inside each rank, a thin outer wrapper preserves distributed group handles (\texttt{WORLD/TP/EP}) and intercepts redundant parallel-runtime initialization so worker processes and NCCL communicators outlive individual engine generations.

On completion, interruption, or uninstallation, \emph{stock handback} advances an idempotent journaled state machine (\texttt{ATTACHED} $\to$ \texttt{RUNNING\_\allowbreak GEN} $\to$ \texttt{QUIESCING} $\to$ \texttt{HANDING\_\allowbreak BACK} $\to$ \texttt{STOCK\_\allowbreak RESTORED}), draining managed workers and finalizing committed receipts before invoking \texttt{launch()} on the upstream binary with the certified standalone \texttt{git diff} and CLI flags and verifying \texttt{deployed()} identity. Because the prior service quiesces before optimization starts, \texttt{HostHandover} performs a coordinated transfer of exclusive GPU ownership rather than zero-downtime live serving; the 1.71~s journal replay time (\S\ref{sec:eval_micro}) therefore measures coordinator takeover rather than cold model boot.

To isolate mutable code from heavy device state without mutating an active generation, FastRSI nests three managed lifetimes inside the outer host reservation (Figure~\ref{fig:lifetimes}a):
\begin{enumerate}\setlength{\itemsep}{0.9pt}\setlength{\parskip}{0.15pt}
  \item \textbf{Host Reservation (\texttt{HostHandover}):} Encloses the campaign's exclusive GPU ownership across takeover and stock handback.
  \item \textbf{Session Vault Lifetime ($\mathcal{L}_{\mathrm{sess}}$):} Spans the full campaign, owning Triton/FlashInfer/CUTLASS compile caches, checkpoint digests, the handover journal, and an \emph{out-of-process weight vault} that pairs shareable 2~MiB CUDA Driver VMM allocations (managed by \texttt{vmm\_vaultd}) with page-locked shared \texttt{memfd} host segments to avoid checkpoint disk rereads across \texttt{R3} replacements.
  \item \textbf{Worker-Group Lifetime ($\mathcal{L}_{\mathrm{proc}}$):} Persists across in-process \texttt{R2} rebuilds and is replaced on \texttt{R3}, owning OS worker processes, imported Python/C++ extensions, CUDA primary contexts, \texttt{WORLD/TP/EP} NCCL communicators, CPU tokenizer/processor factories, mapped weight bindings or retained quantized model objects, and watchdogs.
  \item \textbf{Engine-Generation Lifetime ($\mathcal{L}_{\mathrm{gen}}$):} Retired and rebuilt at quiesced boundaries via native engine constructors on every \texttt{R2} transition, owning candidate configs, rebound Python/Triton callables, request schedulers, model runners, paged KV/state pools, workspaces, and captured CUDA graphs.
\end{enumerate}

\paragraph{Five-operation \texttt{EngineAdapter}.}
Rebuilding $\mathcal{L}_{\mathrm{gen}}$ as a unit delegates internal object wiring back to the engine's own constructors behind a narrow five-operation coordinator contract that isolates engine-specific retirement rules inside versioned adapters. At $\mathcal{L}_{\mathrm{proc}}$ startup, (1)~\texttt{interpose\_\allowbreak factories()} wraps allocators and thread creators, and (2)~\texttt{capture\_\allowbreak model\_\allowbreak assets()} records weight slabs or quantized objects together with loader provenance $\mathcal{A}_w$. On each \texttt{R2} transition, (3)~\texttt{retire\_\allowbreak generation($g$)} frees CUDA graphs, IPC handles, KV pools, and queues, (4)~\texttt{construct\_\allowbreak generation($c_{g+1}$)} invokes native constructors over resident communicators and weights, and (5)~\texttt{verify\_\allowbreak quiescence()} confirms drained streams and complete generation retirement. SGLang's singleton-pool worker runs \emph{retire-then-construct} to bound peak memory under 77\%--94\% HBM occupancy, whereas vLLM~0.30+'s decoupled block manager supports \emph{construct-then-handover} under the same coordinator.

\subsection{The \texttt{R2/R3} Backbone and Provenance Routing}
\label{sec:hier_fv}

\paragraph{Reload economics and tier escalation.}
For steady-state benchmark window $T_{\mathrm{eval}}$ and cold-restart latency $T_{\mathrm{cold}}$, accelerating a fraction $p$ of transitions to $T_{\mathrm{fast}}$ and the remaining $(1-p)$ to $T_{\mathrm{miss}}$ yields sequential trial-rate speedup:
\begin{equation}
  S(p, T_{\mathrm{fast}}, T_{\mathrm{miss}}) = \frac{T_{\mathrm{eval}} + T_{\mathrm{cold}}}{T_{\mathrm{eval}} + p\,T_{\mathrm{fast}} + (1-p)\,T_{\mathrm{miss}}}.
  \label{eq:amdahl}
\end{equation}
Equation~(\ref{eq:amdahl}) bounds sequential single-trial turnaround prior to deliberation or asynchronous overlap. For $T_{\mathrm{eval}} =$ 35--45~s and $T_{\mathrm{cold}} =$ 85--318~s, shrinking a representative 5.9~s \texttt{R2} rebuild to a 0.1~s hot-patch saves only 11.4\%--14.2\% of an \texttt{R2} trial ($T_{\mathrm{eval}} +$ 5.9~s; 1.6\%--4.8\% of a cold-restart trial) while risking stale CUDA-graph replay. Even over an \texttt{R2} miss path ($T_{\mathrm{miss}} =$ 5.9~s), a 0.1~s fast path covering pure CPU knobs ($p =$ 20\%) adds only 2.3\%--2.9\% trial-rate gain, compared with 1.15--1.22$\times$ under cold-restart misses.

Prioritizing broad coverage via native reconstruction, FastRSI relies on \textbf{\texttt{R2} and \texttt{R3} as its common transition backbone}, which runs unmodified when \texttt{R0/R1} are disabled (\S\ref{sec:eval_micro}), handles up to 94.8\% (55/58) of live campaign transitions via managed \texttt{R2} or vault/warm \texttt{R3} reuse, and accelerates \texttt{R2} rebuilds by 2.6--9.8$\times$ over paired \texttt{R3} handovers (\S\ref{sec:eval_micro}). Optional \texttt{R0/R1} hooks fire only when a transition satisfies resident-asset compatibility and the plugin's retained-state safety contract; all other edits escalate monotonically ($\mathrm{R0/R1} \to \mathrm{R2} \to \mathrm{R3}$), while \texttt{R4} provides independent fresh-process certification.

\paragraph{Separating vault, resident-asset, and installed-code state.}
Because topology-batched scheduling reorders candidates relative to their logical ancestry (\S\ref{sec:research_space}), FastRSI tracks four distinct state identities: session vault content $v$, the active worker group's \emph{resident asset epoch} $a$ (sharding layout, bindings, and loader provenance, refreshed on every \texttt{R3} worker-group replacement even when reusing vault slabs $v$), the \emph{installed executable snapshot} $b$, and target candidate $c_k$ (whose logical parent $p(c_k)$ governs attribution rather than physical updates). During materialization of epoch $a$, Python~3.12 \texttt{sys.\allowbreak monitoring} (\texttt{PY\_START} events) and \texttt{os.\allowbreak environ} interception record $\mathcal{A}_w(a) = (\mathcal{F}_{\mathrm{ckpt}}(a), \mathcal{T}_{\mathrm{dist}}(a), \mathcal{P}_{\mathrm{load}}(a), \mathcal{E}_{a}(a))$, avoiding 200~s static AST import crawls that triggered 32/33 false transitive invalidations. Letting $\Delta_{\mathrm{sym}}(a, c_k)$ denote changed symbol identities in $\mathcal{P}_{\mathrm{load}}$'s namespace and $\Delta_{\mathrm{exec}}(b, c_k)$ denote the complete executable diff from $b$ to $c_k$ (including reverted branch edits), \texttt{R2} routing requires both asset compatibility and callable rebinding support:
\begin{equation}
  \begin{aligned}
    &\mathrm{Eligible}_{\mathrm{R2}}(a, b, c_k) \equiv \\[-1pt]
    &\quad \Delta_{\mathrm{sym}}(a, c_k) \cap \mathcal{P}_{\mathrm{load}}(a) = \emptyset
     \land \mathcal{T}_{\mathrm{dist}}(c_k) = \mathcal{T}_{\mathrm{dist}}(a) \\[-1pt]
    &\quad \land (\mathcal{F}_{\mathrm{ckpt}}, \mathcal{E}_{a})(c_k) = (\mathcal{F}_{\mathrm{ckpt}}, \mathcal{E}_{a})(a) \\[-1pt]
    &\quad \land \mathrm{Rebindable}(\Delta_{\mathrm{exec}}(b, c_k)).
  \end{aligned}
  \label{eq:planner}
\end{equation}
Because dynamic \texttt{PY\_START} tracing observes only executed load-time paths rather than cold branches, $\mathrm{Eligible}_{\mathrm{R2}}$ pairs $\mathcal{P}_{\mathrm{load}}(a)$ with an explicit allowlist predicate $\mathrm{Rebindable}(\Delta_{\mathrm{exec}}(b, c_k))$, which holds only when every added, modified, deleted, or reverted symbol between $b$ and $c_k$ obeys the adapter's Python/Triton callable and quantized-snapshot rebinding contract. Edits to module-level initializers, quantization or loader configs, default-argument or decorator bindings, C++/CUDA extensions, or untracked state escalate conservatively to \texttt{R3}, and promoted winners still undergo fresh-process \texttt{R4} verification. BF16/FP8 deployments rebind VMM or \texttt{memfd} weight slabs across \texttt{R2/R3}, whereas NVFP4/MXFP4 deployments retain the processed model object across \texttt{R2} and restore pre-to-post-load attribute snapshots so candidate-attached caches cannot leak across branches.

\subsection{Quiesced \texttt{R2} Transitions, Commit Semantics, and \texttt{R3}}
\label{sec:r2_hazards}

Calling \texttt{importlib.\allowbreak reload()} inside a live worker re-executes top-level initializers without severing stale closures or pybind handles. FastRSI instead pairs creation-site factory wrapping in $\mathcal{L}_{\mathrm{proc}}$ (audited by \texttt{Retirement\allowbreak Tracker}) with initializer-free \texttt{CodeType} rebinding over $\Delta_{\mathrm{exec}}(b, c_k)$, verifying \texttt{co\_freevars} compatibility and serving lazily imported kernel modules from a replica-consistent overlay.

The SGLang \texttt{R2} path executes in four phases (Figure~\ref{fig:lifetimes}b, top), while adapters such as vLLM may reorder retirement while preserving quiescence and cohort publication. Phase~1 checks $\mathrm{Eligible}_{\mathrm{R2}}(a, b, c_k)$ on CPU and drains active requests. Phase~2 retires $\mathcal{L}_{\mathrm{gen}}$ via \emph{graph-and-IPC-before-pool teardown}: \texttt{Graph\allowbreak IpcTracker} runs a two-round TP-local \texttt{all\_\allowbreak gather\_\allowbreak object} barrier to release shared \texttt{Custom\allowbreak AllReduceV2} IPC handles (which otherwise leak from 197 to 4,771 entries) before freeing \texttt{CUDA\allowbreak Graph} arenas, running a generation-scoped GC pass (4.74 $\to$ 0.58~s), executing the \texttt{Retirement\allowbreak Tracker} audit, and releasing KV pools. Phase~3 applies $\Delta_{\mathrm{exec}}(b, c_k)$ via initializer-free \texttt{CodeType} rebinding and restores weight or quantized-attribute snapshots without duplicating device weights. Phase~4 runs native $\mathcal{L}_{\mathrm{gen}}$ constructors using cached CPU tokenizer/processor copies (29.6 $\to$ \mSglangRcRtwo--8.59~s on 8$\times$H20) and blocks publication on a worker-group \texttt{verify\_\allowbreak quiescence()} barrier across all $\mathrm{DP}\times\mathrm{TP}$ ranks. Because SGLang retires the old generation before constructing the next to bound peak memory, \texttt{R2} provides \emph{quiesced cohort-level publication} rather than rollback atomicity: no trial is scored unless all ranks reach readiness, and any constructor or rank fault recovers forward through \texttt{R3} replacement.

On \texttt{R3} handovers (Figure~\ref{fig:lifetimes}b, bottom), retiring workers follow \emph{release-before-allocate} before standby workers initialize CUDA, import shareable VMM slab handles over Unix-domain \texttt{SCM\_RIGHTS} (or \texttt{memfd} host shards) with SHA-256 verification, and refresh epoch $a$. Before forced reloads, \texttt{R3} evicts unleased VMM slabs to prevent duplicate node-wide residency and prunes Linux zombie leases (\texttt{Z}/\texttt{X}/\texttt{x} in \texttt{/proc/<pid>/stat}) prior to group reaping. On the 511~GB serialized DeepSeek-V4.1-Flash checkpoint, the slab-aligned vault footprint is 528.8~GB (492.5~GiB), while peak reserved HBM across weights, KV pool, and graph workspaces reaches 111.7~GiB/GPU. At audited \texttt{R2} checkpoints, zero checkpoint FDs remain open across all eight ranks, enabling 27.6~s forward \texttt{R2} transitions back to a prior snapshot over resident workers.

\section{In-Loop Performance Modeling and Attribution}
\label{sec:revafx}

\begin{figure*}[!t]
  \centering
  \includegraphics[width=\textwidth]{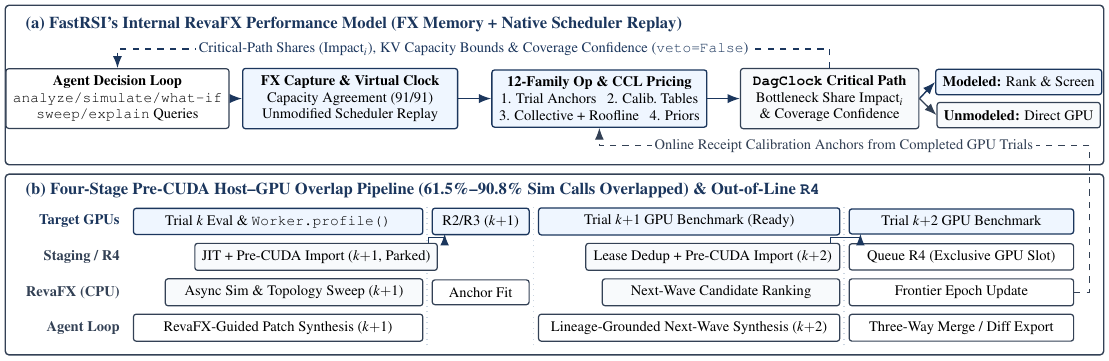}
  \caption{FastRSI's internal RevaFX performance model and four-stage overlap pipeline. (a)~Inside the agent loop, RevaFX combines FX capacity checks (\mRevaOom\ stress suite), 12-family operator pricing, and CPU virtual-clock replay of unmodified engine schedulers without static performance vetoes. (b)~Logical pipeline concurrency overlapping 61.5\%--90.8\% of simulation calls and pre-CUDA module imports with active GPU trials (out-of-line \texttt{R4} runs exclusively on the reserved node with the search clock paused).}
  \label{fig:revafx}
\end{figure*}

\subsection{RevaFX: Scheduler-Replay Modeling Inside FastRSI}
\label{sec:timekeeper}

\paragraph{FX memory accounting and unmodified scheduler replay.}
Because closed-loop RSI progresses as \emph{trial rate $\times$ proposal yield}, accelerating GPU reloads alone leaves the coding agent blind to queueing dynamics and device-memory limits: in an early unguided MoE campaign, the agent averaged 304 shell greps per valid observation while its valid-observation rate fell from 3.35 to 1.91~obs/h. Standalone discrete-event simulators~\cite{vidur} reimplement scheduling separately and drift as upstream engines evolve, whereas static FLOP estimates miss prefill--decode interference~\cite{sarathi} and memory fragmentation.

FastRSI's internal performance-modeling subsystem, \textbf{RevaFX}, closes this gap by reusing engine scheduling code across four stages (Figure~\ref{fig:revafx}a). First, \emph{FX graph capture} decomposes sharded weights, allocator- and slab-aligned CUDA-graph workspaces, and activation buffers across candidate topologies $\mathcal{T}_{\mathrm{dist}}$, predicting per-rank KV capacity that matches physical multi-GPU OOM outcomes on \mRevaOom\ (100\%) configurations. Second, \emph{operator lowering} maps dense and MoE GEMMs, paged and linear attention, normalization, quantization, and collectives into 12 shape-parameterized \texttt{OpDescriptor} families. Third, \emph{scheduler replay} executes the engine's \emph{unmodified} Python request queue, radix/paged KV allocator, and chunked-prefill scheduler on a CPU virtual clock over zero-byte tensor descriptors via \texttt{Virtual\allowbreak WorkerShim}. Across two reference SGLang traces (including 448 cached prefix tokens), replay matches batch composition and KV allocation on 277/277 distinct-prompt and 273/273 shared-prefix steps; reusing the engine scheduler removes policy-implementation drift, though modeled completion times can still diverge under unmodeled timing perturbations. Fourth, \emph{\texttt{DagClock} critical-path pricing} solves a C99 three-stream DAG over host scheduling, GPU compute, and NCCL collectives in 1.9--5.1~s, pricing each node through a four-tier fallback (prior trial calibration anchors $\eta_{\mathrm{cmp}}, \eta_{\mathrm{ccl}}$; profiled hardware operator-latency tables; analytical $\alpha$--$\beta$ collective and Roofline models; and shape priors). From modeled event duration $\Delta\hat{t}(e)$, it computes each operator family's critical-path occupancy share:
\begin{equation}
  \mathrm{Impact}_i(c) = \frac{1}{T_{\mathrm{crit}}} \sum_{e \in \mathcal{P}_{\star} \cap \mathcal{O}_i} \Delta\hat{t}(e),
  \label{eq:impact}
\end{equation}
where $T_{\mathrm{crit}}$ is the modeled critical-path makespan, $\mathcal{P}_{\star}$ is the set of critical-path events, and $\mathcal{O}_i$ is operator family $i$. Because $\sum_i \mathrm{Impact}_i(c) \le 1$, these shares rank current bottlenecks and are re-solved as edits shift the critical path rather than predicting end-to-end speedup directly.

\paragraph{In-loop decision queries vs.\ static vetoes.}
RevaFX operates inside the agent's decision loop rather than as a hard admission gate. Although virtual-clock replay captures memory feasibility (\mRevaOom\ stress-suite agreement), collective scaling, and queueing (\mRevaPooledAcc\ directional agreement across \mRevaCorrect/\mRevaEligible\ eligible candidate--parent pairs; \S\ref{sec:eval_ablations}), pre-execution simulation cannot observe weight-dependent speculative acceptance ($\alpha$ in NEXTN/ReplaySSM) or custom C++/Triton kernel speedups. Retrospectively enforcing a $-$2\% simulated-regression veto across \mRevaValidParents\ valid-parent calibration trials falsely rejects 18 of 77 hardware winners (\mRevaVetoPrune; Figure~\ref{fig:evidence_suite}a), and loosening the threshold still discards real gains (13/77 = 16.9\% at $-$5\% and 12/77 = 15.6\% at $-$10\%).

Accordingly, RevaFX disables throughput-regression vetoes (\texttt{allow\_\allowbreak submit=\allowbreak True}, \texttt{veto=\allowbreak False}) while still flagging capacity-infeasible layouts (KV headroom $\le 0$) prior to GPU submission. The agent inspects these signals through five read-only endpoints: \texttt{analyze} (ranked $\mathrm{Impact}_i$ shares and KV headroom), \texttt{simulate} (virtual-clock trace replay), \texttt{what\_\allowbreak if} (single-factor perturbations), \texttt{sweep} (CPU topology and scheduler screening), and \texttt{explain} (\texttt{profile\_\allowbreak coverage\_\allowbreak pct} and residuals), and triggers on-demand \texttt{Worker.\allowbreak profile()} Kineto traces (3.7--12.3~s) when operator-level visibility is needed.

\subsection{Candidate Lineage and CUDA-Graph Attribution}
\label{sec:research_space}

\begin{figure}[!t]
  \centering
  \includegraphics[width=\columnwidth]{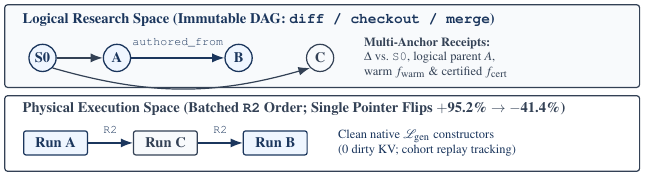}
  \caption{Decoupling logical candidate lineage from topology-batched physical execution ($A \to C \to B$) eliminates baseline-shift attribution flips (+95.2\% vs.\ $-$41.4\% on an ${\sim}$1,822~tok/s candidate).}
  \label{fig:dualspace}
\end{figure}

\paragraph{Decoupling research lineage from cost-scheduled execution.}
Multi-agent RSI batches queued candidates that share $\mathcal{L}_{\mathrm{proc}}$ topologies across fast \texttt{R2} rebuilds, decoupling physical GPU execution order from logical patch ancestry. Overloading a single mutable \texttt{Working} pointer across an $A \to C \to B$ schedule caused an identical candidate (1,822.7 vs.\ 1,821.0~tok/s) to swing from +95.2\% against parent $A$ to $-$41.4\% once intermediate candidate $C$ became the physical predecessor (Figure~\ref{fig:dualspace}). FastRSI therefore separates the logical \emph{research space} (an immutable branching DAG supporting \texttt{diff}, \texttt{checkout}, and three-way \texttt{merge}) from the physical \emph{execution space}. When transitioning to $B$ after $C$, the runtime applies the full executable diff $\Delta_{\mathrm{exec}}(C, B)$ and rebuilds KV pools and CUDA graphs from native constructors so $B$ inherits neither $C$'s code nor its request state, while logging deltas against \texttt{S0}, logical parent $A$, warm incumbent $f_{\mathrm{warm}}$, and certified incumbent $f_{\mathrm{cert}}$.

\paragraph{CUDA-graph replay tracking.}
Because steady-state CUDA-graph replay executes kernels on-device with zero Python calls, request-time line-hit checks fail to confirm patch execution, and single-rank \texttt{try/\allowbreak except} fallbacks generate false positives. FastRSI's \texttt{GraphObserver} instead links capture-time Python call sites to replayed \texttt{CUDAGraph} bucket instances across $\mathrm{TP}\times\mathrm{DP}$ ranks and exposes \texttt{partial=True} fallbacks. Incremental throughput effects of source diffs are verified separately via paired fresh-process comparisons (\S\ref{sec:eval_ablations}).

\section{Pre-CUDA Overlap and Stock Verification}
\label{sec:exec_overlap}

\begin{table}[!t]
\centering
\phantomsection\label{alg:transition}
\scriptsize
\setlength{\tabcolsep}{3.2pt}
\begin{tabularx}{\columnwidth}{@{}r >{\raggedright\arraybackslash}X@{}}
\toprule
\multicolumn{2}{l}{\textbf{Algorithm~1:} Pre-CUDA Overlap and Generation Transition} \\
\midrule
1: & \textbf{Input:} Vault $v$, resident assets $a$, installed snapshot $b$, candidate $c_k$, incumbents $(f_{\mathrm{warm}}, f_{\mathrm{cert}})$ \\
2: & \textbf{Async Preparation} (overlapped behind active GPU trial): \\
3: & \hangindent=0.7em\hspace{0.7em}Run RevaFX capacity/replay; acquire staging lease; warm $\mathcal{L}_{\mathrm{sess}}$ JIT cache \\
4: & \hspace{0.7em}\textbf{if} $\neg\mathrm{Eligible}_{\mathrm{R2}}(a, b, c_k)$ (speculative on active $a,b$) \textbf{then} preload workers \emph{before} \texttt{cuda\allowbreak SetDevice}; \\
   & \hspace{1.4em}cancel speculative lease (keeping DAG node) if superseded or invalidated at barrier \\
5: & \textbf{Quiesced Transition Routing} (upon GPU drain barrier; compute $\Delta_{\mathrm{exec}}(b, c_k)$): \\
6: & \hspace{0.7em}\textbf{if} $\mathrm{Eligible}_{\mathrm{R2}}(a, b, c_k) \land \mathrm{PluginSafe}(b, c_k)$ \textbf{then} apply optional \texttt{R0/R1} hook \\
7: & \hspace{0.7em}\textbf{else if} $\mathrm{Eligible}_{\mathrm{R2}}(a, b, c_k)$ (Eq.~\ref{eq:planner}) \textbf{then} \\
8: & \hspace{1.4em}\textbf{Execute R2} (SGLang order; vLLM constructs before handover): retire IPC/graphs \& pools \\
9: & \hspace{1.4em}Apply $\Delta_{\mathrm{exec}}(b, c_k)$ (\texttt{CodeType} + snapshot restore); call native $\mathcal{L}_{\mathrm{gen}}$ init \\
10: & \hspace{1.4em}On \texttt{R2} retirement/quiescence fault, retry $c_k$ via \textbf{R3}; on candidate init bug, go to line~13 \\
11: & \hspace{0.7em}\textbf{else} \textbf{Execute R3:} release old pools; wake staged (or spawn new) $\mathcal{L}_{\mathrm{proc}}$; \\
12: & \hspace{1.4em}reuse compatible $v$ (or reload $v$); set $a \leftarrow \mathrm{ResidentAssets}(\mathcal{L}_{\mathrm{proc}})$ \\
13: & \hspace{0.7em}If all ranks ready for $c_k$, set $b \leftarrow c_k$; else recover last safe candidate via \textbf{R3} \& abort trial \\
14: & \textbf{Fidelity Screening \& Out-of-Line Certification:} \\
15: & \hspace{0.7em}Score $c_k$ if $\Delta p_{\mathrm{cal}}(c_k) \le 0.060$ (LLM proxy) or PSNR $\ge$ 28~dB (DiT); test vs.\ $f_{\mathrm{warm}}$ \\
16: & \hangindent=1.4em\hspace{0.7em}\textbf{if} improved \textbf{then} run \textbf{R4} (+accuracy); latch $f_{\mathrm{warm}}$ \& update $f_{\mathrm{cert}}$ iff \textbf{R4} confirms non-drifted gain \\
\bottomrule
\end{tabularx}
\vspace{-4pt}
\end{table}

\subsection{Pre-CUDA Worker Staging and Queue-Owned Leases}
\label{sec:pipeline}

\hyperref[alg:transition]{Algorithm~1} coordinates four concurrent lanes (Figure~\ref{fig:revafx}b): (1)~agent hypothesis synthesis, (2)~CPU RevaFX simulation and grid sweeps (overlapping 61.5\%--90.8\% of simulation calls with active GPU benchmarks), (3)~asynchronous JIT kernel compilation into $\mathcal{L}_{\mathrm{sess}}$ plus pre-CUDA worker imports (lines~2--4), and (4)~back-to-back GPU transitions (lines~5--13). On an 8-GPU node operating at 77\%--94\% device-memory occupancy, eagerly pre-spawning standby workers creates a primary-context hazard because \texttt{cuda\allowbreak SetDevice} allocates hundreds of megabytes per rank before the active trial finishes. FastRSI eliminates this overhead with a \textbf{pre-CUDA staging barrier} (line~4): standby $\mathcal{L}_{\mathrm{proc}}$ workers preload lazy-CUDA Python/C++ modules without creating a \texttt{torch.cuda} primary context, assert zero rank GPU memory allocation, and park on an atomic \texttt{run.json} nonce \emph{before} \texttt{cuda\allowbreak SetDevice}, hiding ${\sim}$43~s of \texttt{R3} import latency with $<$0.6\% active-trial perturbation. Queue-owned leases advance through \texttt{PENDING} $\to$ \texttt{STAGING} $\to$ \texttt{PARKED\_\allowbreak PRE\_\allowbreak CUDA} $\to$ \texttt{ACTIVE} $\to$ \texttt{\{COMPLETED, SUPERSEDED\}}, allowing \texttt{abort.json} to reap superseded pre-CUDA leases without discarding their logical DAG nodes.

\subsection{Fidelity Screening, Fresh-Process Certification (\texttt{R4}), and Implementation}
\label{sec:r4_gate}\label{sec:impl}

Prior to throughput scoring, LLM candidates undergo fast warm fidelity screening on fixed teacher-forced calibration sequences $\mathcal{D}_{\mathrm{cal}}$, bounding the mean absolute target-token probability shift:
\begin{equation}
  \begin{aligned}
    \Delta p_{\mathrm{cal}}(c) &= \frac{1}{|\mathcal{D}_{\mathrm{cal}}|}\sum_{(x,y)\in\mathcal{D}_{\mathrm{cal}}}\frac{1}{|y|}\sum_{t=1}^{|y|}\bigl|p_c(y_t\mid x,y_{<t}) \\[-2pt]
    &\quad - p_{\mathrm{ref}}(y_t\mid x,y_{<t})\bigr| \le 0.060.
  \end{aligned}
  \label{eq:fidelity}
\end{equation}
Equation~(\ref{eq:fidelity}) serves as an empirical screening proxy that accommodates parallel floating-point reassociation~\cite{tmbatch,batchinvariant} rather than full-vocabulary TV equivalence, while downstream task accuracy is verified separately in \texttt{R4}. Video-diffusion candidates instead require PSNR $\ge$ 28~dB during exploration and exact evaluated RGB frame SHA-256 agreement upon promotion.

Long-lived workers retain allocator arenas and warm caches that can materially inflate in-loop scores: on PCIe Qwen3.6-27B, an unverified warm plateau overstated fresh-process throughput by 1.36$\times$, while on H20 GLM-5.3, a scheduler tweak posted a +414\% warm gain yet regressed $-$5.1\% on fresh startup. FastRSI therefore separates the warm search incumbent $f_{\mathrm{warm}}$ from the certified deployment incumbent $f_{\mathrm{cert}}$. Beating $f_{\mathrm{warm}}$ triggers multi-regime evaluation in a fresh upstream process (\textbf{R4}, line~16) with all FastRSI wrappers and vault sockets removed, latching $f_{\mathrm{warm}}$ and updating $f_{\mathrm{cert}}$ only when \texttt{R4} confirms fidelity, downstream accuracy, and non-drifted primary-objective improvement. Consequently, a warm-drifted outlier rejected by \texttt{R4} does not permanently pin $f_{\mathrm{warm}}$, though moderate warm underestimates can still prevent valid candidates from reaching \texttt{R4}.

FastRSI ships as a removable Python wheel of 82 modules organized in a seven-layer unidirectional DAG (\texttt{core} $\to$ \texttt{primitives} $\to$ \texttt{engine} $\to$ \texttt{evaluation} $\to$ \texttt{runtime} $\to$ \texttt{campaign} $\to$ \texttt{api/cli}), bundling RevaFX's C99 \texttt{DagClock} solver and a 400-line C vault library that resolves CUDA Driver VMM entry points such as \texttt{cuMemCreate} via \texttt{dlopen}/\texttt{dlsym} and transfers shareable FDs over Unix-domain sockets using \texttt{SCM\_RIGHTS}. Automated AST checks across all 24 generic runtime modules forbid engine-specific branches or implicit \texttt{sitecustomize} hooks outside versioned \texttt{EngineAdapter} plugins (SGLang~0.5.13, vLLM~0.30+, and SGLang-Diffusion~0.5.12), backed by 2,906 unit, protocol, and dual-engine transaction tests.

\begin{table*}[!t]
\centering
\caption{End-to-end search breadth driven by \texttt{DeepSeek-\allowbreak V4.1-\allowbreak Flash} across fork-free upstream SGLang~0.5.13 and SGLang-Diffusion~0.5.12, certified in fresh upstream processes (\texttt{R4}, zero FastRSI dependencies) on NVIDIA RTX PRO~5000, H20, and H800 (dual-engine SGLang + vLLM \texttt{R2/R3} lifecycle portability is audited in Table~\ref{tab:safety_audit}). \emph{Stock \texttt{S0}} lists paired online throughput ($c{=}48$ or $32$); \emph{Batch-128} speedups are relative to paired Batch-128 \texttt{S0} baselines (1,304.9, 621.8, 807.8, 1,053.4, 596.4, 894.8, 761.5, and 1,164.2~tok/s across rows~1--8, respectively).}
\label{tab:e2e_capabilities}
\scriptsize
\setlength{\tabcolsep}{2.2pt}
\begin{tabularx}{\textwidth}{@{}l l c r r r >{\raggedright\arraybackslash}X@{}}
\toprule
\textbf{Workload \& Architecture} & \textbf{Cluster \& Stock Engine} & \textbf{Budget} & \textbf{Stock \texttt{S0}} & \textbf{FastRSI Online (\texttt{R4})} & \textbf{Batch-128 (\texttt{R4})} & \textbf{Discovered Standalone Configuration / Source Patch} \\
\midrule
Qwen3.6-27B (Dense BF16) & 8$\times$H20 SGLang & 2~h & \mQtsHtwentyBase~tok/s & \textbf{\mQtsHtwentyRfour} (\textbf{\mQtsHtwentySpd}) & \textbf{\mQtsHtwentyB} (\textbf{\mQtsHtwentyBSpd}) & $\mathrm{DP}{=}2,\mathrm{TP}{=}4$, NEXTN (3/4), FlashInfer + ReplaySSM, breakable graph \\
Qwen3.6-27B (Dense BF16) & 8$\times$PRO 5000 SGLang & 2~h & \mQtsProBase~tok/s & \textbf{\mQtsProRfour} (\textbf{\mQtsProSpd}) & \textbf{\mQtsProB} (\textbf{\mQtsProBSpd}) & $\mathrm{TP}{=}8$, LPM, FlashInfer lin-attn, 8-step cont.\ decode, chunk 4096 \\
Qwen3.8-Flash (MoE+LinAttn) & 8$\times$PRO 5000 SGLang & 6~h & \mQteProBase~tok/s & \textbf{\mQteProSixhRfour} (\textbf{\mQteProSixhSpd}) & \textbf{\mQteProSixhB} (\textbf{\mQteProSixhBSpd}) & $\mathrm{DP}{=}2,\mathrm{TP}{=}4,\mathrm{EP}{=}4$, NEXTN, MXFP4 + 37L short-conv cache (\mQteProPatchGain) \\
Qwen3.8-Flash (MoE+LinAttn) & 8$\times$H20 SGLang & 2~h & \mQteHtwentyBase~tok/s & \textbf{\mQteHtwentyRfour} (\textbf{\mQteHtwentySpd}) & \textbf{\mQteHtwentyB} (\textbf{\mQteHtwentyBSpd}) & $\mathrm{DP}{=}2,\mathrm{TP}{=}4$, NEXTN (3/4), 40/45 warm, HO-8 \textbf{\mQteHtwentyHeight} (1.80$\times$), TPOT \textbf{\mQteHtwentyTpot~ms} \\
GLM-5.3-Flash (NVFP4 MoE) & 8$\times$PRO 5000 SGLang & 2~h & \mGlmProBase~tok/s & \textbf{\mGlmProRfour} (\textbf{\mGlmProSpd}) & \textbf{\mGlmProB} (\textbf{\mGlmProBSpd}) & $\mathrm{TP}{=}8,\mathrm{EP}{=}8$, NEXTN, breakable graph (+119.4\% raw / +107.3\% \texttt{S0}-norm.\ vs.\ RedRSI) \\
GLM-5.3-Flash (NVFP4 MoE) & 8$\times$H20 SGLang & 6~h & \mGlmHtwentyBase~tok/s & \textbf{\mGlmHtwentySixhRfour} (\textbf{\mGlmHtwentySixhSpd}) & \textbf{\mGlmHtwentySixhB} (1.66$\times$) & $\mathrm{TP}{=}8,\mathrm{EP}{=}8$, NEXTN; 142 trials (102 warm / 99 \texttt{R2}, 45.6\% active GPU duty) \\
DeepSeek-V4.1-Flash (511~GB) & 8$\times$H20 SGLang & 4~h & \mDsBase~tok/s & \textbf{\mDsRtwoBest} (\textbf{\mDsRtwoSpd}) & \textbf{\mDsRtwoB} (\textbf{\mDsRtwoBSpd}) & \mDsObsGain\ obs/h (14 \texttt{R2}, 0 open ckpt FDs, $\Delta p_{\mathrm{cal}}{=}0.019$); 10.5--\mDsRtwoMaxSpd\ ratio \\
Qwen3.6-27B (Cross-Fabric) & 8$\times$H800 SGLang & 2~h & \mQtsHeighthundredBase~tok/s & \textbf{\mQtsHeighthundredRfour} (\textbf{3.29$\times$}) & \textbf{2{,}677.2} (\textbf{2.30$\times$}) & $\mathrm{TP}{=}8$, NEXTN (5/6), Triton attn, overlap (+76.4\% vs.\ RedRSI-Serve) \\
\midrule
Wan2.2-T2V-A14B (20-step DiT) & 4$\times$H20 SGLang-Diff. & 2~h & \mWanBase~s/vid & \textbf{\mWanRfour~s/vid} (\textbf{\mWanSpd}) & RGB SHA-256 exact & HBM encoder/DiT pinning + cross-step conditioning KV cache ($-$45.2\% TTFG) \\
\bottomrule
\end{tabularx}
\vspace{-4pt}
\end{table*}

\section{Evaluation}
\label{sec:eval}

We evaluate FastRSI around four questions:
(1)~\emph{Cross-stack breadth (Table~\ref{tab:e2e_capabilities}, \S\ref{sec:eval_e2e}):} Does FastRSI accelerate dense, hybrid-MoE, quantized, 511~GB frontier-MoE, and video-diffusion workloads without persistent engine forks?
(2)~\emph{External comparison (Table~\ref{tab:community_pk}, \S\ref{sec:eval_e2e}):} Under matched 2~h search budgets, how does FastRSI compare against modular RSInfer~\cite{rsinfer} and fork-based RedRSI-Serve~\cite{redrsi}?
(3)~\emph{Subsystem ablations (Figures~\ref{fig:convergence}--\ref{fig:evidence_suite}, Table~\ref{tab:multiseed_ablation}, \S\ref{sec:eval_ablations}):} Holding the coding-agent backbone and \texttt{R4} protocol fixed, what do managed \texttt{R2/R3} transitions, internal \texttt{RevaFX} modeling, synthesized source patches, and four-stage pre-CUDA overlap each contribute?
(4)~\emph{Stability, accuracy, and removability (Table~\ref{tab:safety_audit}, \S\ref{sec:eval_micro}):} Does the runtime avoid resource drift, preserve downstream task accuracy and strict SLOs, recover from faults, and uninstall cleanly across two GPU architectures and two serving engines?

\subsection{Experimental Setup and Methodology}
\label{sec:eval_setup}

We evaluate FastRSI across \mTotalCampaigns\ closed-loop campaigns on three GPU platforms: PCIe~5.0 8$\times$NVIDIA RTX PRO~5000 (Blackwell SM120, 72~GB GDDR7), NVSwitch 8$\times$NVIDIA H20 (Hopper SM90, 141~GB HBM3e), and NVSwitch 8$\times$NVIDIA H800 (Hopper SM90, 80~GB HBM3). Serving campaigns run over SGLang~0.5.13 and SGLang-Diffusion~0.5.12 (4$\times$H20 on Wan2.2) under active search budgets of 2~h for standard runs, 4~h for the 511~GB MoE, and 6~h for extended runs, complemented by dual-engine SGLang~0.5.13 and vLLM~0.30+ lifecycle and fault-injection suites (\S\ref{sec:eval_micro}). Total serving-node usage reaches $H_8 = \frac{1}{8}\sum_j n_j T_j > 750$ 8-GPU-equivalent node-hours (excluding remote coding-agent API inference), encompassing all \mTotalCampaigns\ campaigns, \mLlmRfourCount\ LLM and \mDitRfourCount\ DiT multi-regime \texttt{R4} batches, and two 100-step stress sequences.

Every \texttt{R4} batch first benchmarks the paired stock \texttt{S0} baseline on the reserved GPUs before measuring the promoted artifact on its primary objective (online throughput at $c{=}48$ for Qwen, $c{=}32$ for GLM/DeepSeek, or 20-step video latency). Each batch also runs diagnostic checks across Batch-128 saturation, cold-KV \emph{Holdout-8} (\texttt{HO-8}, $c{=}8$, excluded from \texttt{RevaFX} calibration), $\mathrm{BS}{=}1$ decode TPOT, open-loop Poisson arrivals ($\lambda{=}3.0$~req/s) under strict SLOs ($\mathrm{TTFT}_r \le$ 1,000~ms, $\mathrm{TPOT}_r \le$ 25~ms), and 100-problem MMLU-Pro and GSM8K subsets. Wall-clock budgets count active search time only, pausing during exclusive out-of-line \texttt{R4} batches (which remain included in $H_8$), and valid-observation rates (obs/h) divide fidelity-passing trials by active search time. Throughout \S\ref{sec:eval}, \emph{upstream} refers to the original engine release executing the exported config and standalone diff with zero FastRSI hooks; from 2.0~s \texttt{nvidia-smi} samples, we compute mean GPU utilization and active duty $D_{20} = \frac{1}{N}\sum_{t=1}^N \mathbf{1}\{\bar{u}_t \ge 20\%\}$.

\textbf{Coding-agent backbone and comparison controls.}
Every FastRSI campaign and internal ablation uses the cost-efficient open-weight \textbf{DeepSeek-V4.1-Flash} coding agent (distinct from the 511~GB DeepSeek-V4.1-Flash serving checkpoint tuned in Table~\ref{tab:e2e_capabilities}). We separate \emph{complete-workflow external comparisons} (\S\ref{sec:eval_e2e}), which evaluate \textbf{RSInfer}~\cite{rsinfer} and \textbf{RedRSI-Serve}~\cite{redrsi} under matched 2~h serving-side budgets and identical request traces in fresh server processes of each system's required runtime (custom runtime for RSInfer, fork server without search RPCs for RedRSI-Serve, and hook-free upstream SGLang \texttt{R4} for FastRSI), from \emph{controlled internal ablations} (\S\ref{sec:eval_ablations}). Because external workflows differ in orchestration, forks, and pre-existing optimizations, our internal ablations isolate subsystem causality by holding the \texttt{DeepSeek-\allowbreak V4.1-\allowbreak Flash} agent, base prompts, non-treatment tools, lineage manager, fidelity gates, and \texttt{R4} protocol fixed. Across paired runs, we vary only FastRSI's internal mechanisms between \textbf{Cold} (serial native restarts; managed \texttt{R2/R3}, staging/vault, and \texttt{RevaFX} off), \textbf{Warm} (FastRSI w/o \texttt{RevaFX}: managed \texttt{R2/R3} and staging/vault on; \texttt{RevaFX} off), and \textbf{Full} (complete FastRSI with both managed \texttt{R2/R3} transitions and in-loop \texttt{RevaFX} modeling on). All ratios and percentage deltas are computed from unrounded receipts.

\subsection{Cross-Stack Breadth and External System Comparison}
\label{sec:eval_e2e}\label{sec:eval_community}

\begin{table*}[!t]
\centering
\caption{Comparison of complete optimization workflows under matched 2~h serving-side search budgets and identical workload traces. Each promoted single-candidate deployment is measured in a fresh server process of its required runtime (custom runtime for RSInfer; fresh fork server without search RPCs for RedRSI-Serve; hook-free upstream SGLang \texttt{R4} for FastRSI). \emph{Paired \texttt{S0}} lists stock online throughput evaluated on each system's node (speedup $= \text{Fresh Online}/\text{Paired \texttt{S0}}$); \emph{Managed / Trials} reports managed \texttt{R2/R3} reuse transitions over total GPU trials; \emph{GPU Duty (Mean)} reports $D_{20}$ and campaign mean (\textsuperscript{\S}~on 8$\times$H20 [SM90] using our stock upstream checkpoints without custom \texttt{rsinfer-\allowbreak packages} porting, Qwen3.6-27B completed evaluation while attempted runs on the three MoE checkpoints and a separate \texttt{control apply} EAGLE update returned HTTP~400).}
\label{tab:community_pk}
\scriptsize
\setlength{\tabcolsep}{2.2pt}
\begin{tabularx}{\textwidth}{@{}>{\raggedright\arraybackslash}X l r r r r r l r@{}}
\toprule
\textbf{Deployment \& Cluster (2~h Budget)} & \textbf{System} & \textbf{Paired \texttt{S0}} & \textbf{Fresh Online (tok/s)} & \textbf{Batch-128} & \textbf{Holdout-8} & \textbf{TPOT (ms)} & \textbf{Managed / Trials} & \textbf{GPU Duty (Mean)} \\
\midrule
Qwen3.6-27B (Dense BF16) & RSInfer~\cite{rsinfer}\textsuperscript{\S} & \mQtsHtwentyBase & \mQtsHtwentyRsinfer\ (0.98$\times$) & 2{,}732.8 & 253.1 & 27.08 & Custom units & 6.7\% (3.4\%) \\
8$\times$NVIDIA H20 & RedRSI-Serve~\cite{redrsi} & 1{,}525.9 & 3{,}789.1 (2.48$\times$) & 3{,}461.1 & \textbf{1{,}051.5} & 2.71 & Engine fork RPC & 12.1\% (7.0\%) \\
 & \textbf{FastRSI} & \mQtsHtwentyBase & \textbf{\mQtsHtwentyRfour} (\textbf{\mQtsHtwentySpd}) & \textbf{\mQtsHtwentyB} & 1{,}030.0 & \textbf{\mQtsHtwentyTpot} & \textbf{Managed (55/58)} & \textbf{33.1\%} (\textbf{23.6\%}) \\
\midrule
Qwen3.6-27B (Cross-Fabric) & RedRSI-Serve~\cite{redrsi} & \mQtsHeighthundredBase & 2{,}118.5 (1.87$\times$) & 1{,}763.4 & \textbf{942.8} & 3.46 & Engine fork RPC & 14.1\% (6.6\%) \\
8$\times$NVIDIA H800 & \textbf{FastRSI} & \mQtsHeighthundredBase & \textbf{\mQtsHeighthundredRfour} (\textbf{3.29$\times$}) & \textbf{2{,}677.2} & 789.1 & \textbf{3.18} & \textbf{Managed (21/25)} & \textbf{24.8\%} (\textbf{16.8\%}) \\
\midrule
Qwen3.8-Flash (MoE+LinAttn) & RedRSI-Serve~\cite{redrsi} & \mQteHtwentyBase & \mQteHtwentyRed\ (2.50$\times$) & 3{,}208.3 & 715.0 & 7.24 & Engine fork RPC & 16.7\% (8.9\%) \\
8$\times$NVIDIA H20 & \textbf{FastRSI} & \mQteHtwentyBase & \mQteHtwentyRfour\ (2.51$\times$) & \textbf{\mQteHtwentyB} & \textbf{\mQteHtwentyHeight} & \textbf{\mQteHtwentyTpot} & \textbf{Managed (40/45)} & \textbf{26.4\%} (\textbf{15.8\%}) \\
\midrule
GLM-5.3-Flash (NVFP4 MoE) & RedRSI-Serve~\cite{redrsi} & 581.6 & 599.2 (1.03$\times$) & 666.2 & 352.0 & 9.38 & Engine fork RPC & 12.4\% (8.1\%) \\
8$\times$RTX PRO 5000 & \textbf{FastRSI} & \mGlmProBase & \textbf{\mGlmProRfour} (\textbf{\mGlmProSpd}) & \textbf{\mGlmProB} & \textbf{465.5} & \textbf{6.43} & \textbf{Managed (32/41)} & \textbf{32.8\%} (\textbf{27.4\%}) \\
\bottomrule
\end{tabularx}
\vspace{-4pt}
\end{table*}

\paragraph{Cross-stack optimization breadth (Table~\ref{tab:e2e_capabilities}).}
Across nine end-to-end deployments spanning five model families and three GPU platforms (with dual-engine vLLM \texttt{R2/R3} portability audited in \S\ref{sec:eval_micro}), FastRSI achieves \mEtwoeSpdRange\ online LLM speedups (1.66--5.30$\times$ at Batch-128) and \mWanSpd\ Wan2.2 video-diffusion speedup (\mWanRfour~s/vid, 489.1~vid/h, identical evaluated RGB frames) in fresh upstream processes (\texttt{R4}). Three architectural patterns explain where FastRSI uncovers its largest gains. First, interconnect bandwidth governs parallelism and batching: on NVSwitch 8$\times$H20 Qwen3.6-27B, FastRSI adopts $\mathrm{DP}{=}2,\mathrm{TP}{=}4$ with NEXTN, FlashInfer linear attention, ReplaySSM, and breakable prefill graphs to reach \mQtsHtwentyRfour~tok/s (\mQtsHtwentySpd), whereas on PCIe 8$\times$RTX PRO~5000, avoiding cross-replica synchronization favors $\mathrm{TP}{=}8$ with 8-step continuous decode and 4096-token chunking to reach \mQtsProRfour~tok/s (\mQtsProSpd, \mQtsProDuty\ active duty). Second, profiling-guided code synthesis removes framework overhead beyond CLI flags: on Qwen3.8-Flash, a 37-line short-convolution weight cache pairs with $\mathrm{DP}{=}2,\mathrm{TP}{=}4,\mathrm{EP}{=}4$ and MXFP4 to reach \mQteProSixhRfour~tok/s (\mQteProSixhSpd\ online, \mQteProSixhBSpd\ Batch-128), while on Wan2.2, pinning DiT encoders alongside a synthesized cross-step conditioning KV cache eliminates redundant text projections across all 20 denoising steps. Third, resident \texttt{R2} rebuilds keep closed-loop search practical at frontier memory footprints, lifting 511~GB DeepSeek-V4.1-Flash to \mDsRtwoBest~tok/s (\mDsRtwoSpd\ online, \mDsRtwoBSpd\ Batch-128).

\paragraph{Comparison against external optimization workflows (Table~\ref{tab:community_pk}).}
Across all four matched 2~h comparison groups, FastRSI delivers higher Batch-128 throughput, lower $\mathrm{BS}{=}1$ TPOT, and 1.6--2.7$\times$ higher active GPU duty $D_{20}$, leading online throughput in three groups and matching within +0.7\% in the fourth. RedRSI-Serve retains higher low-concurrency Holdout-8 throughput on both Qwen3.6-27B deployments because FastRSI specializes \texttt{NEXTN} draft depth (3/4 or 5/6) and $\mathrm{DP}{=}2,\mathrm{TP}{=}4$ layouts for the primary $c{=}48$ target, introducing extra draft overhead at $c{=}8$:
\begin{itemize}\setlength{\itemsep}{0.9pt}\setlength{\parskip}{0.15pt}
  \item \emph{vs.\ Fork-Based RedRSI-Serve~\cite{redrsi}:}
  Operating solely with \texttt{DeepSeek-\allowbreak V4.1-\allowbreak Flash} and without frontier outer-loop meta-auditors (\S\ref{sec:limitations}), FastRSI delivers 119.4\% higher raw online throughput on PRO~5000 GLM-5.3-Flash (107.3\% \texttt{S0}-normalized after accounting for the 5.8\% batch-to-batch \texttt{Paired S0} offset, alongside 2.28$\times$ Batch-128 and 2.6$\times$ GPU duty). It leads online throughput by 76.4\% (51.8\% Batch-128) on H800 Qwen3.6-27B and by 20.8\% (2.7$\times$ GPU duty) on H20 Qwen3.6-27B. On H20 Qwen3.8-Flash, online throughput matches within single-run variance (+0.7\%), while Batch-128 rises 5.4\%, Holdout-8 rises 13.9\%, and $\mathrm{BS}{=}1$ TPOT drops 37.2\%.
  \item \emph{vs.\ Modular RSInfer~\cite{rsinfer}:}
  Although RSInfer~v3 ships dedicated SM100 packages for several MoE families, evaluating our tested checkout on 8$\times$H20 (SM90) against stock upstream checkpoints without custom package porting completed only on Qwen3.6-27B at \mQtsHtwentyRsinfer~tok/s (0.98$\times$ \texttt{S0}). On that workload, FastRSI leads by \mQtsHtwentyVsRsinfer\ online with 11.3$\times$ lower $\mathrm{BS}{=}1$ TPOT and 100.0\% versus 97.4\% Poisson SLO compliance. Attempted runs on the three MoE checkpoints and a \texttt{control apply} EAGLE hot-patch returned HTTP~400, while video DiTs lie outside RSInfer's scope.
\end{itemize}

\begin{figure*}[!t]
  \centering
  \includegraphics[width=0.97\textwidth]{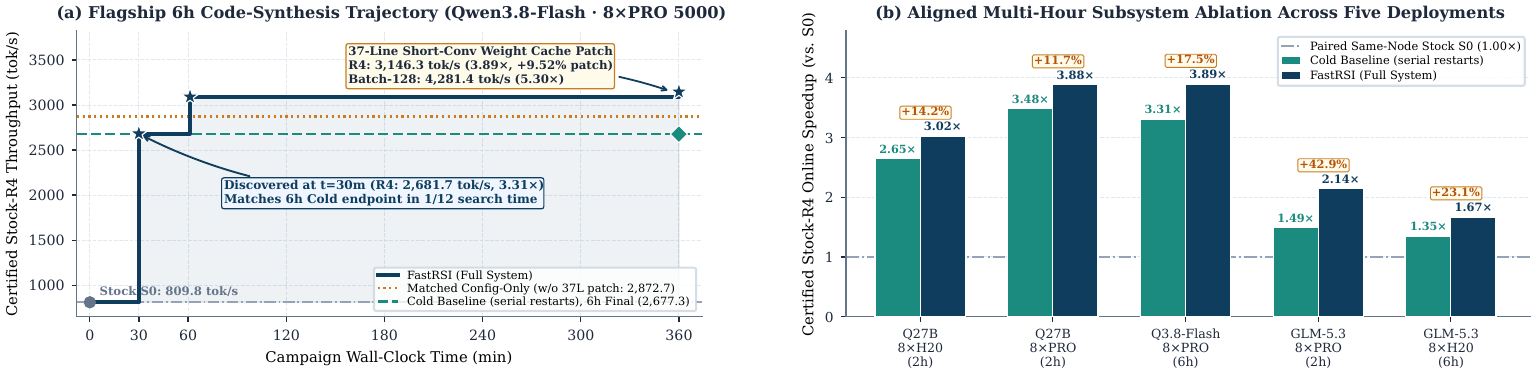}
  \caption{Flagship code-evolution trajectory and multi-hour ablations in fresh upstream processes (\texttt{R4}). (a)~On 6~h 8$\times$RTX PRO~5000 Qwen3.8-Flash (109 trials, 65 source edits), a candidate discovered at 30~min and certified in \texttt{R4} (\mQteProThirtymRfour~tok/s, 3.31$\times$) matches the 6~h endpoint of serial \emph{Cold} search (\mQteProSixhCold~tok/s, managed \texttt{R2/R3} and internal RevaFX off) in one-twelfth of the search time. Full FastRSI reaches \mQteProSixhRfour~tok/s (\mQteProSixhSpd\ online, \mQteProSixhBSpd\ Batch-128), adding \mQteProPatchGain\ over its configuration-only counterpart (\mQteProPatchNoDiff~tok/s) via a 37-line short-convolution weight cache. (b)~Across five standard-checkpoint (2--6~h) ablations holding the \texttt{DeepSeek-\allowbreak V4.1-\allowbreak Flash} agent and \texttt{R4} protocol fixed, FastRSI lifts certified \texttt{R4} online throughput by \mAlignedGainMin\ to \mAlignedGainMax\ (from unrounded \texttt{tok/s}) over \emph{Cold} search (+6.6\% online and \mDsObsGain\ obs/h in the 4~h, 511~GB MoE run; \S\ref{sec:eval_ablations}).}
  \label{fig:convergence}
\end{figure*}

\subsection{Ablation Study}
\label{sec:eval_ablations}\label{sec:eval_v4}

\begin{table*}[!t]
\centering
\caption{Subsystem ablations: (A)~RevaFX capacity screening, chronological directional agreement (\mRevaTrials\ GPU trials, \mRevaValidParents\ valid-parent pairs, \mRevaEligible\ pairs with measured $|\Delta|\ge 1\%$), live \texttt{Full} vs.\ \texttt{Warm} \texttt{R4} ablation, and retrospective static-veto false-prune rates (77 hardware winners); (B)~configuration-conditional fresh-process (\texttt{R4}) source-patch isolation and quantized-MoE warm \texttt{R2}; (C)~8-candidate 4-stage pipeline replay (8$\times$H20 GLM-5.3-Flash); and (D)~audited 511~GB DeepSeek-V4.1-Flash \texttt{R2} transitions.}
\label{tab:multiseed_ablation}
\scriptsize
\setlength{\tabcolsep}{4.0pt}
\begin{tabularx}{\textwidth}{@{}>{\raggedright\arraybackslash}X r r r@{}}
\toprule
\textbf{A. RevaFX Modeling \& Veto Analysis} & \textbf{Evaluated Cohort} & \textbf{Observed Agreement / Loss} & \textbf{Operational Effect} \\
\midrule
Capacity feasibility check & 91 stress; 966 live admitted & \textbf{\mRevaOom\ stress}; \textbf{0 live OOMs} & Screens infeasible layouts \\
Chronological dir.\ agreement & \mRevaEligible\ pairs ($|\Delta|{\ge}1\%$, of \mRevaValidParents) & \textbf{\mRevaCorrect/\mRevaEligible} (\textbf{\mRevaPooledAcc}); Cfg \textbf{80/105} (\textbf{76.2\%}) & Q27B: \textbf{25/29} (\textbf{86.2\%}), \textbf{16/18} (\textbf{88.9\%}) \\
Live \texttt{R4} ablation (\texttt{Full} vs.\ \texttt{Warm}) & 8$\times$H20 Qwen3.6-27B (2~h) & \textbf{\mQtsHtwentyB} vs.\ \mQtsHtwentyNoSimB~tok/s (B128) & \textbf{\mQtsHtwentyBGain\ B128}, \textbf{+5.4\% Online} \\
Retrospective $-$2\% / $-$5\% veto & 77 hardware winners (\mRevaValidParents\ valid) & \textbf{18/77} (\textbf{\mRevaVetoPrune}) / \textbf{13/77} (\textbf{16.9\%}) & True winners falsely pruned \\
\midrule
\textbf{B. Cond.\ \texttt{R4} Patch \& Warm \texttt{R2}} & \textbf{Tuned Cfg / R3} & \textbf{With Patch / R2} & \textbf{Marginal Delta} \\
\midrule
37L short-conv cache (Q3.8@PRO, 6~h, Online) & \mQteProPatchNoDiff~tok/s & \textbf{\mQteProSixhRfour~tok/s} & \textbf{\mQteProPatchGain} (TPOT $-$4.4\%) \\
33L PCIe IPC AllReduce (Q3.8@PRO, Online) & 1{,}692.3~tok/s & \textbf{1{,}766.9~tok/s} & \textbf{+4.41\%} (HO-8 +1.85\%) \\
MoE cache + SM120 tile (GLM@PRO) & 963.4~tok/s & \textbf{1{,}046.4~tok/s} & \textbf{+8.62\%} (Batch-128) \\
RedRSI promoted diff vs.\ cfg (Q3.8@H20) & 2{,}677.2~tok/s & \mQteHtwentyRed~tok/s & $-$1.94\% (TPOT +9.1\%) \\
Quant.\ MoE source reload (\texttt{R3} vs.\ \texttt{R2}) & 95.1 / 97.1~s & \textbf{25.8 / 28.8~s} & \textbf{3.69$\times$ / 3.37$\times$ faster} \\
\midrule
\textbf{C. 4-Stage Loop (8-Cand.\ Replay)} & \textbf{Loop Wall} & \textbf{Switch Sum} & \textbf{GPU Util.\ Mean (P50)} \\
\midrule
\texttt{P0}: Serial cold (8 stock boots) & 1{,}564.1~s & 1{,}023.6~s & 24.1\% (0.0\%) \\
\texttt{P1}: Serial \texttt{R0/R2} + Vault & 889.9~s (1.76$\times$) & 338.0~s & 34.8\% (7.1\%) \\
\texttt{P2}: + Pre-stage (serial, no overlap) & 892.3~s (1.75$\times$) & 337.7~s & 34.7\% (6.1\%) \\
\textbf{\texttt{P3}: + Async (\mAsyncSpd\ vs.\ \texttt{P2})} & \textbf{691.3~s} (\textbf{\mOverlapSpd}) & \textbf{278.8~s} & \textbf{43.3\%} (\textbf{\mOverlapPfivezero}) \\
\midrule
\textbf{D. 511~GB MoE (8$\times$H20 Micro-Gate)} & \textbf{Ref.\ Cold Launch} & \textbf{FastRSI \texttt{R2}} & \textbf{Cold/Tx Ratio} \\
\midrule
\texttt{T1/T2}: Cap 64 / Overlap sched. & 317.57~s & \textbf{17.14 / 13.61~s} & \textbf{18.5$\times$ / 23.3$\times$} (0 ckpt FD) \\
\texttt{T3} / Revert (residual-norm layer) & 317.57~s & \textbf{30.20 / 27.62~s} & \textbf{10.5$\times$ / 11.5$\times$} \\
\bottomrule
\end{tabularx}
\vspace{-3pt}
\end{table*}

\begin{figure*}[!t]
  \centering
  \includegraphics[width=0.98\textwidth]{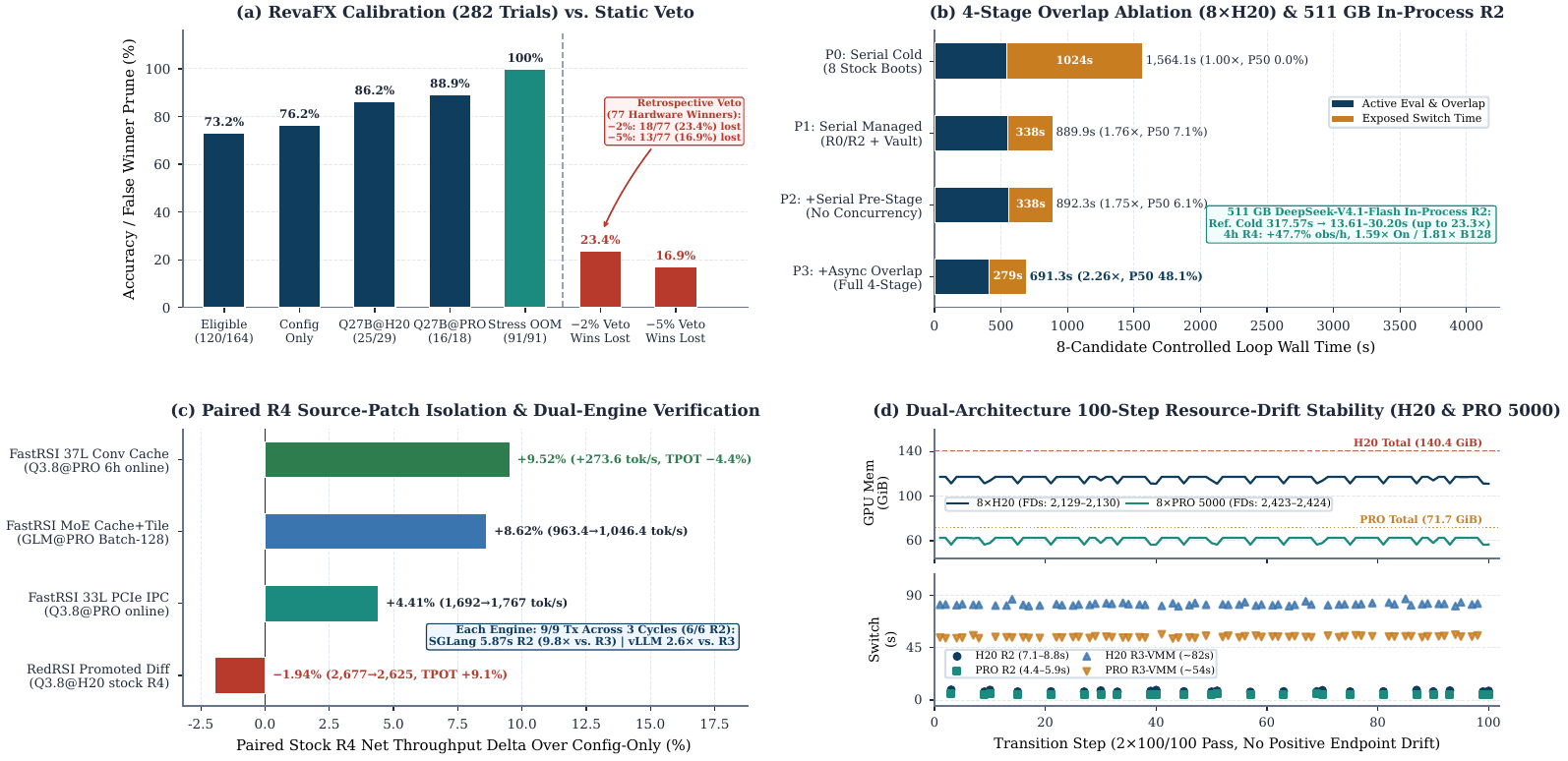}
  \caption{Subsystem ablation and bounded-duration stability evidence across SGLang and vLLM. (a)~RevaFX chronological directional agreement (\mRevaCorrect/\mRevaEligible\ = \mRevaPooledAcc\ overall, up to 88.9\% on Q27B; \mRevaOom\ stress capacity agreement) contrasted against retrospective $-$2\%/$-$5\% static vetoes (18/77 = \mRevaVetoPrune\ and 13/77 = 16.9\% hardware winners lost). (b)~Controlled 8-candidate pipeline (1,564.1 $\to$ 889.9 $\to$ 892.3 $\to$ 691.3~s across \texttt{P0}--\texttt{P3} [\mOverlapSpd\ overall, \mAsyncSpd\ incremental \texttt{P3}-over-\texttt{P2} speedup], median GPU utilization 0.0\% $\to$ \mOverlapPfivezero) and 511~GB DeepSeek-V4.1-Flash \texttt{R2} transitions (13.61--30.20~s vs.\ 317.57~s reference launch). (c)~Configuration-conditional fresh-process (\texttt{R4}) source-patch deltas (37-line short-conv cache \mQteProPatchGain\ vs.\ fork-decoupled RedRSI diff $-$1.94\%) and 9/9 transitions per engine across three \texttt{R2}$\to$\texttt{R3}$\to$\texttt{R2} cycles. (d)~Dual-architecture 100-step resource-drift stability across 8$\times$H20 (SM90) and 8$\times$RTX PRO~5000 (SM120).}
  \label{fig:fidelity_safety}\label{fig:evidence_suite}\label{fig:v4_closedloop}
\end{figure*}

Table~\ref{tab:multiseed_ablation} and Figure~\ref{fig:evidence_suite} isolate four internal mechanisms inside FastRSI.

\textbf{1. Internal \texttt{RevaFX} modeling, directional agreement, and static-veto cost.}
Table~\ref{tab:multiseed_ablation}A and Figure~\ref{fig:evidence_suite}a evaluate \texttt{RevaFX} across historical campaign receipts and a live \texttt{Full} versus \texttt{Warm} ablation. Per-rank capacity screening matches physical multi-GPU OOM outcomes on \mRevaOom\ stress configurations and incurs zero unexpected GPU OOMs across 966 admitted live checks. Across \mRevaTrials\ chronologically ordered GPU trials (\mRevaValidParents\ with valid logical parents, of which \mRevaEligible\ exhibit $|\Delta| \ge 1\%$ parent-relative throughput change), calibrating strictly on prior receipts $\mathcal{R}_{<k}$ yields \mRevaCorrect/\mRevaEligible\ (73.17\%) directional agreement: 80/105 (76.19\%) on config-only edits and 40/59 (67.80\%) on code-touching edits, reaching 25/29 (86.21\%, Spearman $\rho{=}0.748$) on H20 Qwen3.6-27B and 16/18 (88.89\%) on PRO~5000 Qwen3.6-27B.

In the live 2~h 8$\times$H20 Qwen3.6-27B ablation, enabling \texttt{RevaFX} inside FastRSI (\texttt{Full} vs.\ \texttt{Warm}) lifts certified \texttt{R4} Batch-128 throughput by \mQtsHtwentyBGain\ (\mQtsHtwentyB\ vs.\ \mQtsHtwentyNoSimB~tok/s) and online throughput by +5.4\% (4,577.8 vs.\ 4,341.8~tok/s across 58 vs.\ 42 trials). Retrospectively applying a hard $-$2\% or $-$5\% simulated-regression veto across the 77 observed hardware winners in \mRevaValidParents\ valid-parent trials instead prunes 18/77 (23.4\%) or 13/77 (16.9\%) of true winners (56 or 43 total trials), confirming why \texttt{RevaFX} ranks candidates without throughput vetoes.

\textbf{2. Incremental source-patch effects at fixed tuned configurations.}
Paired fresh-process \texttt{R4} comparisons isolate configuration-conditional source-diff contributions at each selected CLI configuration (Table~\ref{tab:multiseed_ablation}B, Figure~\ref{fig:evidence_suite}c). On PRO~5000 Qwen3.8-Flash, \texttt{Worker.\allowbreak profile()} exposed repeated \texttt{aten::to/\allowbreak \_to\_copy} casts inside SGLang's short-convolution layer. A synthesized 37-line weight cache populates before stream capture when \texttt{not torch.\allowbreak cuda.\allowbreak is\_\allowbreak current\_\allowbreak stream\_\allowbreak capturing()}, so both eager prefill and captured decode graphs to reuse cast weights for \mQteProPatchGain\ higher online throughput (\mQteProPatchNoDiff\ $\to$ \mQteProSixhRfour~tok/s, +273.6~tok/s) and 4.4\% lower $\mathrm{BS}{=}1$ TPOT (4.83 $\to$ 4.62~ms). On Wan2.2, our DiT conditioning KV cache similarly reuses text projections across all 20 denoising steps.

Earlier PCIe patches contribute +4.41\% online throughput via a 33-line IPC AllReduce bucket ladder and +8.62\% at Batch-128 via MoE workspace caching and SM120 tiling, while post-load attribute snapshots accelerate quantized-MoE source reloads by 3.37--3.69$\times$ over \texttt{R3} (25.8--28.8~s vs.\ 95.1--97.1~s). By contrast, stripping RedRSI-Serve's promoted 124-line source diff from its selected H20 Qwen3.8-Flash CLI configuration on stock SGLang raises throughput from \mQteHtwentyRed\ to 2,677.2~tok/s, indicating a $-$1.94\% online regression (+9.1\% higher TPOT; up to $-$5.3\% across other uncoupled diffs), while its fork-coupled diffs on PRO~5000 GLM-5.3 and Qwen3.6-27B fail to boot on stock SGLang.

\textbf{3. Managed pipeline overlap and joint multi-hour search gains.}
In a controlled 8-candidate replay on 8$\times$H20 GLM-5.3-Flash with 12~s think intervals (Table~\ref{tab:multiseed_ablation}C, Figure~\ref{fig:evidence_suite}b), serial cold restarts (\texttt{P0}) spend 1,023.6~s of 1,564.1~s switching (0.0\% median GPU utilization), whereas serial \texttt{R0/R2} and vault transitions (\texttt{P1}) cut switch time by 67.0\% to finish in 889.9~s (1.76$\times$ speedup, 7.1\% median utilization). Serial pre-staging without concurrency (\texttt{P2}, 892.3~s, 6.1\% median utilization) provides no standalone gain, but adding asynchronous overlap (\texttt{P3}) lowers wall time to 691.3~s (\mOverlapSpd\ vs.\ \texttt{P0} at \mOverlapPfivezero\ median GPU utilization), delivering an incremental \mAsyncSpd\ \texttt{P3}-over-\texttt{P2} speedup ($-$22.5\% wall time) and trimming 58.9~s of exposed transition wait.

Across five paired multi-hour ablations on standard ($<$100~GB) LLM checkpoints (Figure~\ref{fig:convergence}b), full FastRSI (\texttt{Full}) outperforms serial \texttt{Cold} search by \mAlignedGainMin--\mAlignedGainMax\ in certified \texttt{R4} online throughput. Specifically, \texttt{Full} gains \mGlmProVsCold\ on 2~h PRO~5000 GLM-5.3 (1,314.4 vs.\ 920.1~tok/s), \mGlmHtwentySixhVsCold\ on 6~h H20 GLM-5.3 (1,427.8 vs.\ 1,159.7~tok/s across 142 vs.\ 79 trials), +17.5\% on 6~h PRO~5000 Qwen3.8-Flash (3,146.3 vs.\ 2,677.3~tok/s), +14.2\% on 2~h H20 Qwen3.6-27B (4,577.8 vs.\ 4,009.1~tok/s), and \mQtsProVsCold\ on 2~h PRO~5000 Qwen3.6-27B (2,502.7 vs.\ 2,240.6~tok/s). On Wan2.2 video diffusion, \texttt{Full} cuts time-to-first-gain by 45.2\% (1,620.5 vs.\ 2,954.6~s, or 27.0 vs.\ 49.2~min).

\textbf{4. In-process \texttt{R2} transitions on a 511~GB frontier MoE.}
On DeepSeek-V4.1-Flash (111.7~GiB/GPU peak reserved HBM; Table~\ref{tab:multiseed_ablation}D), a reference cold launch including cold JIT compilation and full-bucket graph capture takes 317.57~s. Across four audited in-process \texttt{R2} transitions reusing warm $\mathcal{L}_{\mathrm{sess}}$ compile caches and candidate-specific graph buckets (covering a 64-request cap, overlap scheduling, and a residual-norm edit plus forward revert, with 0 open checkpoint FDs at audited points), rebuilds complete in 13.61--30.20~s (10.5--\mDsRtwoMaxSpd\ cold-launch-to-transition ratio). In a separate 4~h closed-loop campaign, \texttt{Full} executes 24 GPU trials (14 \texttt{R2}, 6 warm \texttt{R3}) versus 17 cold restarts in \texttt{Cold}, lifting valid-observation rate over active search time (including final drain) by \mDsObsGain\ (5.54 vs.\ 3.75~obs/h). In fresh-process \texttt{R4} checks, \texttt{Full} outperforms \texttt{Cold} across every regime: \mDsRtwoBest\ vs.\ \mDsColdRfour~tok/s online (+6.6\%), \mDsRtwoB\ vs.\ \mDsColdB~tok/s at Batch-128 (+8.5\%), 482.5 vs.\ 433.5~tok/s on Holdout-8 (+11.3\%), and \mDsRtwoTpot~ms vs.\ 9.20~ms $\mathrm{BS}{=}1$ TPOT.

\subsection{Stability, Dual-Engine Portability, and Removability}
\label{sec:eval_micro}

\begin{table}[!t]
\centering
\caption{Bounded-duration stability, dual-engine (\texttt{SGLang} + \texttt{vLLM}) portability, removability, and fresh-process (\texttt{R4}) correctness audits. Panel~A reports runtime lifecycle audits; Panel~B summarizes downstream accuracy (100-problem MMLU-Pro and GSM8K subsets, 1\%/item granularity) and open-loop Poisson strict-SLO compliance ($\lambda{=}3.0$~req/s, $\mathrm{TTFT}_r \le$ 1,000~ms, $\mathrm{TPOT}_r \le$ 25~ms).}
\label{tab:safety_audit}
\scriptsize
\setlength{\tabcolsep}{1.7pt}
\begin{tabularx}{\columnwidth}{@{}>{\raggedright\arraybackslash}X r r@{}}
\toprule
\multicolumn{3}{@{}l@{}}{\textbf{A. Runtime Stability, Portability \& Removability}} \\
\midrule
\textbf{Audit \& Scope} & \textbf{Pass} & \textbf{Observed Endpoint / Latency} \\
\midrule
SM120 100-step (8$\times$PRO) & \textbf{100/100} & \texttt{R2}: \textbf{4.36--5.91~s} ($-$44.7\% mix) \\
SM120 mem / FD (1$\to$100) & \textbf{0 drift} & 64,023$\to$57,927~MiB; FD 2,423--2,424 \\
SM90 100-step (8$\times$H20) & \textbf{100/100} & \texttt{R2}: \textbf{7.07--8.81~s} ($-$46.5\% mix) \\
SM90 mem / FD (1$\to$100) & \textbf{0 drift} & 120,120$\to$113,760~MiB; FD 2,129--2,130 \\
Dual \texttt{R2/R3} (3 cyc./eng.) & \textbf{9/9 ea.} & Med.\ \textbf{\mSglangRcRtwo} / \textbf{\mVllmRcRtwo~s} (SGL/vLLM) \\
Fault recovery (4 classes) & \textbf{4/4} & \textbf{16.1~s} mean; next \texttt{R2} \textbf{5.39~s} \\
Workloads / venv handback & \textbf{5/5, 27/27} & Clean stock restore, 0 residual files \\
\bottomrule
\end{tabularx}\par\vspace{2.5pt}\noindent
\setlength{\tabcolsep}{2.6pt}%
\begin{tabularx}{\columnwidth}{@{}>{\raggedright\arraybackslash}X r r r@{}}
\toprule
\multicolumn{4}{@{}l@{}}{\textbf{B. Fresh-Process (\texttt{R4}) Accuracy \& Strict-SLO Verification}} \\
\midrule
\textbf{Deployment (\texttt{S0}$\to$\texttt{R4})} & \textbf{MMLU-Pro} & \textbf{GSM8K} & \textbf{Strict SLO} \\
\midrule
8$\times$H20 Qwen3.6-27B & 79\%$\to$81\% & 90\%$\to$90\% & \textbf{100.0\%} \\
8$\times$PRO Qwen3.6-27B & 79\%$\to$79\% & 89\%$\to$91\% & \textbf{100.0\%} \\
8$\times$H20 Qwen3.8-Flash & 40\%$\to$40\% & 71\%$\to$69\% & \textbf{100.0\%} \\
8$\times$PRO Qwen3.8-Flash & 36\%$\to$40\% & 60\%$\to$58\% & \textbf{100.0\%} \\
8$\times$PRO GLM-5.3-Flash & 86\%$\to$87\% & 31\%$\to$35\% & \textbf{100.0\%} \\
8$\times$H20 GLM-5.3-Flash & 85\%$\to$90\% & 29\%$\to$32\% & \textbf{100.0\%} \\
8$\times$H20 DeepSeek-V4.1 & 88\%$\to$88\% & 89\%$\to$88\% & \textbf{100.0\%} \\
4$\times$H20 Wan2.2-T2V-A14B & \multicolumn{2}{c}{\textbf{RGB SHA-256 exact}} & DiT (20-step) \\
\bottomrule
\end{tabularx}
\vspace{-3pt}
\end{table}

Figure~\ref{fig:evidence_suite}d and Table~\ref{tab:safety_audit} evaluate bounded-duration stability, dual-engine portability, correctness, and clean removal:
\begin{itemize}\setlength{\itemsep}{0.9pt}\setlength{\parskip}{0.15pt}
  \item \textbf{Dual-architecture 100-step resource stability (Table~\ref{tab:safety_audit}A):}
  Across two 100-step GLM-5.3-Flash sequences (each mixing 24 \texttt{R2}, 60 \texttt{R3-VMM}, and 16 resident steps), all 200/200 steps pass on Blackwell PCIe (8$\times$RTX PRO~5000) and Hopper NVSwitch (8$\times$H20). Relative to paired stock cold restarts over the same 100-step transition mix, mean transition latency drops from 81.65~s to 45.19~s ($-$44.7\%) on PRO~5000 and from 131.81~s to 70.47~s ($-$46.5\%) on H20, with \texttt{R2} rebuilds remaining within 4.36--5.91~s on PRO~5000 and 7.07--8.81~s on H20 (8.59~s median on an 86-\texttt{R2} stress run). Endpoint device memory shows no positive growth (64,023 $\to$ 57,927~MiB and 120,120 $\to$ 113,760~MiB), open FDs vary by at most one (2,423--2,424 and 2,129--2,130), and 4/4 high-pressure reloads succeed at 77.2\%--93.8\% memory occupancy.

  \item \textbf{Dual-engine transitions and fault recovery (Table~\ref{tab:safety_audit}A):}
  On 8$\times$H20 Qwen3.6-27B ($\mathrm{DP}{=}2,\mathrm{TP}{=}4$) with \texttt{R0/R1} plugins disabled, both SGLang and vLLM pass 9/9 transitions (18/18 total) across three cycles of two \texttt{R2} rebuilds (retaining PIDs and weights) and one vault \texttt{R3} handover. SGLang \texttt{R2} finishes in \textbf{\mSglangRcRtwo~s} median (9.8$\times$ faster than 57.66~s \texttt{R3}; 7.15~s on hybrid architectures), while vLLM \texttt{R2} finishes in \mVllmRcRtwo~s median (2.6$\times$ faster than 87.53~s \texttt{R3}). Under injected syntax, OOM, silent-logit, and rank-termination faults, workers recover via \texttt{R3} (16.1~s mean on SGLang) and immediately resume 5.39~s SGLang and 32.62~s vLLM \texttt{R2} rebuilds, while journaled coordinator takeover finishes in 1.71~s.

  \item \textbf{Fidelity screening, Poisson SLOs, and downstream accuracy (Table~\ref{tab:safety_audit}B):}
  Under open-loop Poisson arrivals ($\lambda{=}3.0$~req/s), all promoted LLM artifacts sustain 100.0\% strict-SLO compliance ($\mathrm{TTFT}_r \le$ 1,000~ms, $\mathrm{TPOT}_r \le$ 25~ms) in fresh \texttt{R4} processes, compared with 97.4\% for RSInfer and 99.1\% for PCIe \texttt{S0}. Empirical target-token shift stays within $\Delta p_{\mathrm{cal}} \le 0.060$ ($\Delta p_{\mathrm{cal}} = 0.0185$ on 511~GB DeepSeek-V4.1-Flash), Wan2.2 produces SHA-256 identical evaluated RGB frames, and across all seven \texttt{S0}$\to$\texttt{R4} LLM pairs on 100-problem MMLU-Pro and GSM8K subsets (1\%/item granularity), downstream accuracy shows no degradation beyond two-item sampling variance (Table~\ref{tab:safety_audit}B).

  \item \textbf{Removable plugin lifecycle (Table~\ref{tab:safety_audit}A):}
  Across 27/27 isolated virtual-environment cycles spanning packaging, wheel install, live attach, stock handback, wheel uninstall, and stock retest, uninstalling FastRSI leaves zero residual plugin files, hooks, or runtime dependencies in audited environment paths.
\end{itemize}

\section{Discussion and Related Work}
\label{sec:discussion}

\subsection{Discussion and Limitations}
\label{sec:limitations}

\paragraph{Reconfigurable inference engines and handover scope.}
Production serving stacks treat parallel layouts, schedulers, memory pools, and kernels as boot-time constants; elevating an \emph{engine generation} ($\mathcal{L}_{\mathrm{gen}}$) into a first-class lifecycle boundary inside SGLang and vLLM accelerates \texttt{R2} rebuilds by 2.6--9.8$\times$ over paired \texttt{R3} handovers (10.5--23.3$\times$ cold-launch-to-transition ratio on a 511~GB checkpoint) without clean-slate rewrites. Today, \texttt{HostHandover} assumes reserved single-node allocations during an optimization window and quiesces the prior server before handoff; extending generation reconstruction to multi-node disaggregation and hitless shadow handovers remains open work.

\paragraph{In-process update contract and failure semantics.}
Although generation reconstruction narrows retained state, arbitrary Python or native edits remain unsafe in process: dynamic loader provenance records only executed materialization paths, so edits to module-level initializers, default-argument or decorator bindings, compiled C++/CUDA libraries (\texttt{.so}), loader-time weight repacking, or uncaptured quantized attributes escalate to \texttt{R3}. Keeping an 8-GPU worker group resident also occupies HBM during isolated single-GPU kernel microbenchmarks, making sleepable host-pinned weight vaults paired with \texttt{RevaFX}'s zero-GPU topology sweeps and live \texttt{DagClock} price feedback a natural extension. Because SGLang's retire-before-construct order discards the old generation before rebuilding to cap peak HBM, failed builds recover forward via \texttt{R3} rather than rolling back in place, and our 100-step suites verify bounded-duration stability rather than a formal guarantee over unbounded runs.

\paragraph{Coding-agent scaling versus runtime bandwidth.}
Closed-loop serving RSI depends jointly on proposal quality and verification throughput, and recent systems allocate budgets differently: $\mu$Smith~\cite{musmith} runs multi-day frontier agents (\texttt{Claude Opus~5.5}), RedRSI-Serve~\cite{redrsi} pairs inner solvers with frontier outer meta-auditors (\texttt{Gemini}/\texttt{Codex}), and RSI-Kernel~\cite{rsikernel} invests upfront policy-learning tokens. We fix a single cost-efficient open-weight agent (\texttt{DeepSeek-\allowbreak V4.1-\allowbreak Flash}) to isolate runtime acceleration without confounding agent budgets. Pairing FastRSI with stronger frontier models over longer horizons should raise kernel-synthesis ceilings orthogonally, whereas under short budgets proposal stochasticity means higher trial rates widen discovery opportunities without guaranteeing a higher terminal score on every individual run.

\paragraph{Modeling, selection recall, fidelity, and trust.}
Replaying the engine's native scheduler inside \texttt{RevaFX} eliminates policy-implementation drift, though misestimated operator timings can still perturb simulated queues. Fresh-process \texttt{R4} certification prevents inflated warm scores from advancing $f_{\mathrm{cert}}$ (for instance, 2048- versus 4096-token chunking on 8$\times$H800 differed by 2\% in-loop but 17.0\% in \texttt{R4}); rejecting warm-drifted \texttt{R4} failures stops $f_{\mathrm{warm}}$ from pinning too high, yet moderate in-loop underestimates can still screen out valid candidates, trading certification cost against recall. Finally, $\Delta p_{\mathrm{cal}}$ is an empirical screening proxy rather than a formal equivalence proof, and FastRSI operates as a trusted experimentation runtime rather than a sandbox for adversarial code.

\subsection{Related Work}
\label{sec:related}

\paragraph{Generative serving engines and simulation.}
Modern LLM and diffusion serving builds on continuous batching~\cite{orca}, paged KV pools~\cite{vllm}, radix caching~\cite{sglang}, chunked prefill~\cite{sarathi}, prefill--decode disaggregation~\cite{distserve,mooncake}, and statistical multiplexing~\cite{alpaserve}, extended by low-precision attention and quantization~\cite{fa3,flashinfer,nvfp4}, speculative decoding~\cite{eagle}, and multi-step DiT pipelines~\cite{wan}. FastRSI attaches to these engines without persistent forks under empirical target-token fidelity screening~\cite{tmbatch,batchinvariant}, while its internal \texttt{RevaFX} model replaces standalone discrete-event reimplementations~\cite{vidur} with virtual-clock replay of the engine's unmodified Python scheduler.

\paragraph{Kernel compilers and agentic code synthesis.}
Tensor compilers (Ansor~\cite{ansor}, Triton~\cite{triton}, TileLang~\cite{tilelang}) and operator benchmarks (KernelBench~\cite{kernelbench}) focus on isolated kernel performance, while LLM-driven synthesizers (FunSearch~\cite{funsearch}, AlphaEvolve~\cite{alphaevolve}, AI CUDA Engineer~\cite{aicudaengineer}, RSI-Kernel~\cite{rsikernel}, MAGOS~\cite{magos}) automate kernel and megakernel discovery and repository-level frameworks~\cite{swebench,infradev,seis,infrarsi} extend agentic editing to full codebases. Together Compiler~\cite{tkcc} explores continual inference compilation through a tiered persistent execution engine and parallelism cost model, whereas FastRSI enables removable closed-loop experimentation directly on unmodified upstream serving engines.

\paragraph{Dynamic software updating, restart residency, and serving RSI.}
Classical DSU and recovery systems (Microreboot~\cite{microreboot}, POLUS~\cite{polus}, Ksplice~\cite{ksplice}, Kitsune~\cite{kitsune}) and commit protocols~\cite{twopc,tlaplus} motivate component-scoped reconstruction over in-place state patching. For LLM serving, SwiftReboot~\cite{swiftreboot} accelerates SGLang restarts via a client--server residency layer and pre-initialized standby process that preserve CUDA contexts and compatible executable CUDA graphs across restarts, complementing FastRSI's in-process generation reconstruction and closed-loop search workflow. Among serving RSI systems (Table~\ref{tab:design_space}), RSInfer~\cite{rsinfer} and $\mu$Smith~\cite{musmith} construct modular or specialized engines, FleetRSI~\cite{fleetrsi} disaggregates agents from GPU pools, RedRSI-Serve~\cite{redrsi} couples dual-loop agents with RSI-adapted engine forks and persistent weight/graph caches, Armil~\cite{armil} enforces operator verification contracts, and Assay~\cite{assay} wraps stock vLLM in gate-guarded restart loops. FastRSI instead unifies removable \texttt{R2/R3} generation reconstruction, VMM/SHM weight vaults, internal \texttt{RevaFX} scheduler replay, and fresh-process \texttt{R4} certification behind one five-method adapter.

\section{Conclusion}
\label{sec:conclusion}

Rapid closed-loop experimentation on production inference engines requires neither full process restarts on every edit nor fragile mutation of live execution state. FastRSI makes an \emph{engine generation} the unit of replacement: native constructors rebuild candidate-dependent schedulers, memory pools, and GPU graphs over resident workers and weights (\texttt{R2}), while pre-CUDA staging and weight-vault reuse accelerate worker-group replacement on incompatible edits (\texttt{R3}). Inside FastRSI, \texttt{RevaFX} replays the engine's unmodified Python scheduler on a virtual clock to rank candidates without static throughput vetoes, and fresh upstream processes (\texttt{R4}) certify exported deployments with zero runtime dependencies. Evaluated on SGLang and SGLang-Diffusion with dual-engine \texttt{R2/R3} portability verified on vLLM, FastRSI accelerates controlled eight-candidate loops by \mOverlapSpd\ and improves certified online throughput by \mAlignedGainMin--\mAlignedGainMax\ over serial cold-restart search across five standard-checkpoint ablations (+6.6\% in a 4~h, 511~GB run), delivering \mEtwoeSpdRange\ online LLM speedups and \mWanSpd\ faster Wan2.2 video generation over paired stock baselines.

{\footnotesize\raggedright}

\end{document}